\documentclass[pra,twocolumn,showpacs,preprintnumbers,superscriptaddress]
{revtex4}

\usepackage{times}
\usepackage{bm}
\usepackage{float}
\usepackage{graphicx}
\usepackage{amsbsy}
\usepackage{amsmath,mathtools}
\usepackage{amsfonts}
\usepackage{amsthm}
\usepackage{xcolor}
\usepackage{dcolumn}
\usepackage{booktabs}
\usepackage{enumitem}
\usepackage{multirow}

\newcommand{\CGME}{C_{\mathrm{GME}}}

\newcommand{\slocc}{\textsc{slocc}}

\begin{document}
	
	\theoremstyle{plain}
	\newtheorem{theorem}{Theorem}
	\newtheorem{lemma}[theorem]{Lemma}
	\newtheorem{corollary}[theorem]{Corollary}
	\newtheorem{proposition}[theorem]{Proposition}
	\newtheorem{conjecture}[theorem]{Conjecture}
	\theoremstyle{definition}
	\newtheorem{definition}[theorem]{Definition}
	\theoremstyle{remark}
	\newtheorem*{remark}{Remark}
	\newtheorem{example}{Example}
	
	\title{Neural Network Prediction of Quantum Entanglement from Randomized Measurement Statistics}
	\author{Shruti Aggarwal}
	\email{17shruti.a@gmail.com}
	\affiliation{Delhi Technological University, Shahbad Daulatpur, Delhi-110042, Delhi, India}
	\affiliation{School of Engineering and Technology, Vivekananda Institute of Professional Studies - Technical Campus, AU- Block (Outer Ring Road), Pitampura, Delhi - 110034, India}
	
	\author{R.K. Agrawal}
	\email{rkajnu@gmail.com}
	\affiliation{School of Computer and System Sciences, Jawaharlal Nehru University, New Delhi, India}
	
	\author{S. Indu}
	\email{s.indu@dtu.ac.in}
	\affiliation{Delhi Technological University, Shahbad Daulatpur, Delhi-110042, Delhi, India}
	

\begin{abstract}
	Entanglement sits at the heart of quantum information science, unlocking applications across modern  physics. However,  robust methods for its detection and quantification remain elusive.  Measuring entanglement in a generic mixed state experimentally requires reconstructive quantum tomography, which demands an exponentially large number of measurements.  We propose a machine learning assisted protocol that circumvents this bottleneck, quantifying entanglement between arbitrary subsystems using only a number of shots linear in subsystem size, and with no prior knowledge of the state or its spectrum. Randomized measurements characterize large quantum systems by analyzing the statistics of random operations, enabling access to quantities such as partial transpose (PT) moments, which we use to estimate entanglement. In this work, we employ a neural network that learns the nonlinear mapping between experimentally accessible PT moments and the concurrence based entanglement measure, bypassing the need for full state reconstruction. Our experiments demonstrate that PT moments carry sufficient information to predict bipartite as well as genuine  multipartite concurrence measure of quantum entanglement. Interestingly, our results show that PT moments can be used to quantify entanglement in the regime where it goes undetected by the well known moment based detection criteria. Hence, the resulting framework makes entanglement quantification practical for a broad class of quantum systems, including those on near-term quantum devices.
\end{abstract}
\maketitle

\section{Introduction}
Entanglement has profound applications in quantum communication \cite{brassard1993,cozzolino}, quantum cryptography \cite{ekert1991,gisin2002}, quantum computing \cite{vanden2013}, and beyond. Therefore, harnessing its full potential is crucial for the development of quantum technologies. Quantum states produced by an experiment are unknown and require further investigation about their characteristics. Several key questions may arise in an experiment: How can we verify whether the generated state is truly entangled? And if so, how can the amount of entanglement be quantified using an appropriate measure? These are non-trivial questions, and numerous approaches have been proposed to address them \cite{guhnereview}. These approaches span a wide range of methods, including Bell inequalities, construction of entanglement witnesses, measurement of nonlinear properties of quantum states, and approximations of positive maps \cite{aggarwal2021, sa22, shrutijtp25}.\\
Quantum state tomography (QST) is a standard technique for reconstructing a quantum state by probing its density matrix, from which entanglement properties can be determined. However, a major drawback  of QST is that the number of measurements required grows exponentially with the size of the quantum system. While compressed sensing methods have been proposed to reduce this overhead, the measurement requirements remain exponentially large \cite{gross2010}. Entanglement witnesses offer a resource-efficient alternative by reducing the number of measurement settings. However, their utility is fundamentally limited to detection; they serve as quantitative measures only in special cases, such as quasi-pure states \cite{park2010}. Hence, characterizing entanglement in the noisy intermediate scale quantum (NISQ) era is significantly challenging \cite{friis2019}.\\
 For bipartite pure states, entanglement can be characterized completely using Schmidt decomposition \cite{schmidt1907}. The Schmidt coefficients fully capture the nonlocal properties of a quantum state. It has been shown that, in principle, any measure of entanglement can be expressed in terms of Schmidt coefficients \cite{bennet1996}. However, physically relevant quantum states are generically mixed, corrupted by decoherence from the environment, or arising as a subsystem of a larger entangled system. Thus, designing scalable, experimentally feasible protocols to detect and quantify entanglement in mixed states without full state tomography remains a central open challenge \cite{guhnereview, eltschka2014}.
 Considerable effort has also gone into understanding entanglement in mixed states, and several measures have been proposed for this purpose \cite{divincenzo1996, vedral1998, horoprl2000}. To extend entanglement measures from pure states to mixed states, one can use the convex roof construction \cite{uhlmann2010}. A well-known instance of this approach is the entanglement of formation, which generalizes entanglement entropy to mixed states \cite{divincenzo1996}. In practice, however, there is no known way to compute these measures efficiently for a generic mixed state without knowing its full spectrum. 
 Other computable measures called Negativity and Logarithmic negativity are entanglement monotones that require full spectrum of the partial transpose (PT) \cite{vidal2002, plenio2005}. For an unknown state, this requires full state tomography whose resource cost grows rapidly with increased system size \cite{renner2012}.\\
 Randomized measurements (RMs) characterize a large quantum system by performing random operations and analyzing the resulting statistics, avoiding direct estimation \cite{aaronson,preskill2020}. This idea underlies techniques such as randomized benchmarking for quantum gates, fidelity estimation for quantum states, and several variants of state tomography \cite{flammia, franca}. It has been shown that partial transpose moments can be estimated by performing local randomized measurements on the state, followed by post processing using the classical shadows mechanism \cite{brydges19,elben2020}. Moment based schemes have been used in literature extensively for detection of quantum entanglement \cite{horoekert2002, neven2021, guhneprl21, shrutipra24, shrutiqip24, mukherjee2025}. Recently, Tarabunga and Haug introduced quantitative entanglement witnesses based on partial transpose and realignment moments \cite{tarabunga2026}. Although it is not itself an entanglement monotone, it serves as a bipartite entanglement measure by being a lower bound on the PT negativity.  Chakrabarty and Majumdar further showed that the logarithmic negativity of a many-body state can be estimated from a finite number of even PT moments \cite{majumdararxiv26}.  However, quantification of entanglement using moment based criteria remains compartively  less explored. The difficulty is that the relation between a few PT moments and the entanglement measure is highly nonlinear and depends on the structure of the underlying spectrum of the state. Analytic bounds are limited by their fixed formula and cannot fully use the information contained in the measured moments. The classical data obtained from RMs enables the compressed representation of the quantum system. It captures a broad spectrum of the system's properties, creating possibilities for tackling quantum many-body problems through classical approaches like machine learning \cite{sbose2018, elben2023}. Machine learning (ML) has recently provided efficient  alternatives for characterization of entanglement \cite{luopra2023, zhang2024, superjj26}. Recent papers discusses the potential of classical and quantum algorithms for quantification of entanglement in bipartite and multipartite quantum systems \cite{feng2024, fried2025, rev2026, linpra2026}. Support vector machines have been used to generate entanglement witnesses for bipartite and tripartite entangled states \cite{greenwood23, vintskevich}. Researchers have discovered that neural networks can extract entanglement information accurately while requiring far fewer measurement settings than conventional approaches \cite{lin2023,pan2024,wang2025, janpla22}. Hence, learning based methods have already been explored for many body entanglement detection and measurement. However, a systematic data driven estimator of entanglement from a small set of PT moments, one that can exploit the typical spectral structure of physically relevant states, remains to be established.\\
In this work, we turn our attention to the problem of quantifying the amount of entanglement in quantum systems. To address this, we use machine learning to learn the relation between the PT moments and the concurrence measure of entanglement directly from data. We consider a supervised learning scenario, where the training data consist of experimentally accessible PT moments of quantum states, each accompanied by a label indicating the amount of entanglement. The ML algorithm based on artificial neural network then predicts the output label for new partial moments based data different from those encountered during training. Under a plausible physically motivated assumption, one may prove that the classical ML model can learn to quantify entanglement accurately with sufficient amounts of training data. We have demonstrated the efficiency of our moment based approach over the other feature selection strategies using a comparative analysis involving mutual information. This direct estimation of concurrence avoids full state reconstruction and is experimentally feasible. Notably, our results show that PT moments can be used to estimate entanglement in the region where moment based detection criteria fails, thereby extending the reach of moment based entanglement characterization.\\
The paper is organized as follows: In section II, we give an overview of the foundational concepts of quantum entanglement theory; the functioning of randomized measurement toolbox for measuring PT moments; and a discussion about artificial neural networks. In section III, we present our ANN architecture for quantifying the bipartite concurrence in two-qubit system. In section IV, we extend our framework to three-qubit system and analyse the performance of our model. Finally, we conclude in section V.

\section{Preliminaries}
In this section we collect the background needed for the rest of the paper. We first review the definition of quantum entanglement for bipartite systems. Further we discuss a few separability criteria followed by entanglement measures. Next, we describe the randomized measurement protocol for estimating the partial transpose moments. We then introduce the framework of artificial neural networks (ANNs), describing how a feedforward network maps input features to an output through layers of neurons connected by weights and nonlinear activation functions. Finally, we define the standard metrics used to evaluate the performance of a regression model.

\subsection{Quantum Entanglement}
Let us assume there are two quantum systems $A$ and $B$ one owned by Alice and the other by Bob. The physical states of these systems are described by the Hilbert spaces $\mathcal{H}_A$ and $\mathcal{H}_B$.
Let $\mathcal{B(H)}$ be the set of bounded linear operators on a Hilbert space $\mathcal{H}$. Let $\rho_{AB} \in \mathcal{B(H)}$ be a density matrix representing a bipartite quantum state defined on $\mathcal{H} = \mathcal{H}_A \otimes \mathcal{H}_B$. The state $\rho_{AB}$ is called separable if 
\begin{eqnarray}
	\rho_{AB} = \sum_{i} p_i \rho_i^A \otimes \rho_i^B \; \text{with}\; p_i \geq 0 \; \forall i \;\text{and}\; 0 \leq p_i \leq 1 \label{sepdef}
\end{eqnarray}
where $\rho_i^{A/B}$ are the states of the individual subsystem $\mathcal{H}_{A/B}$ for all $i$. Otherwise, $\rho_{AB}$ is entangled.\\
\noindent To determine whether a given quantum state is separable or entangled is called separability problem. A wide variety of entanglement criteria exist in the literature for deciding whether a given state is entangled. One of them is the positive partial transpose (PPT) criterion, also known as the Peres--Horodecki criterion \cite{peres96,horopla96}. Mathematically, the PPT criterion rests on the partial transpose of the density matrix, an operation that permutes specific elements of the matrix. Let us begin our discussion with the definition of partial transposition. \\
Any state $\rho_{AB}$ described on $\mathcal{H}_A \otimes \mathcal{H}_B$ can be expressed as follows in the computational basis:
\begin{eqnarray}
	\rho_{AB} = \sum_{ijkl} \rho_{ijkl} |i\rangle \langle j| \otimes |k\rangle \langle l|.
\end{eqnarray}
The partial transposition of $\rho_{AB}$ with respect to the subsystem $A$ is given as 
\begin{eqnarray}
	\rho^{T_A}_{AB} = [\mathcal{T} \otimes \mathbb{I}] (\rho_{AB}) =  \sum_{ijkl} \rho_{ijkl} |j\rangle \langle i| \otimes |k\rangle \langle l|
\end{eqnarray}
where $\mathcal{T}$ represents the transposition operator and $\mathbb{I}$ is the identity operator acting on the subsystems $A$ and $B$, respectively. Refer to Appendix I for density matrix representation of partial transposition on two-qubit and three-qubit states.\\
The PPT criterion is a sufficient criterion for the detection of entanglement \cite{peres96,horopla96}. It states that if a state is separable then it has positive partial transpose. If atleast one eigenvalue of the partially transposed matrix is negative, the state is certfied as entangled and called negative partial transpose entangle state (NPTES). In higher dimensional  $(d_1 \otimes d_2)$ systems, where $d_1 d_2 > 6$, there exist positive partial transpose entangled states (PPTES), also known as bound entangled states (BES). PPT criterion has also been used to obtain a quantitative measure of entanglement known as \textit{Negativity}. For a bipartite state $\rho_{AB}$, negativity is defined as $\mathcal{N}(\rho_{AB}) = \sum_{\lambda < 0} \lambda$  where $\lambda$ denotes the negative eigenvalue of $\rho_{AB}^{T_B}$. \\
The PPT criterion is based on the transposition map, which is positive but not completely positive, and therefore cannot be realized as a physical operation. To overcome this limitation, several approaches have been proposed, including the structural physical approximation (SPA) and criteria based on partial transpose moments \cite{shrutipra23}. Elben et al proposed a scheme for entanglement detection based on moments of the partially transposed density matrix \cite{elben2020}. Further, moment based methods for detection of bound entangled states and genuine multipartite entangled states have also been developed \cite{shrutipra24}.
The $p_3$-PPT criteria to detect bipartite entanglement is based on the first three moments of the partially transposed density matrix (PT moments). For a bipartite state $\rho_{AB}$, PT moments are defined as follows:
\begin{eqnarray}
	p_k = Tr[(\rho_{AB}^{T_B})^k] \;\;\; \text{for} \;\; k = 1, 2, ., ., ., n.
\end{eqnarray}
The first moment $p_1 = Tr[\rho_{AB}] = 1$ follows trivially from the trace normalization of the density matrix. The second PT moment $p_2 = Tr[(\rho_{AB})^2]$ equals the purity of the state $\rho_{AB}$. It measures the mixedness of the states and ranges from $1/d_1d_2$ for maximally mixed states to 1 for pure states in $d_1 \otimes d_2$ dimensional system.  
The $p_3$-PPT criteria states that the following inequality holds for any bipartite state $\rho_{AB}$ with positive partial transpose, i.e.,
\begin{eqnarray}
	p_3 \geq p_2^2 \label{p3ppt}
\end{eqnarray}
The violation of the above inequality indicates that the state $\rho_{AB}$ is an NPTES.
 Prior work has demonstrated that partial moments are measurable by preparing several identical copies of the state and applying a network of controlled SWAP gates, effectively implementing a cyclic permutation operator whose expectation value directly yields the desired moment \cite{cai2008,bart2015,sbose2018}.

\subsubsection*{Entanglement measures}
While the criteria above can certify that a state is entangled, they do not say how strongly. 
Entanglement measures are used to quantify the amount of entanglement in quantum states. An entanglement measure $E(\rho)$ for a quantum state $\rho$, is a function that satisfies the following properties:
\begin{enumerate}
	\item $E(\rho) = 0$ for separable states.
	\item $E(\rho) > 0$ for entangled states.
	\item It is convex, i.e., $E(\sum_i p_i \rho_i) \leq \sum_i p_i E(\rho_i)$ 
	\item It is non-increasing under local operations and classical communications (LOCC denoted by $\mathcal{L}$), i.e., $E(\mathcal{L} (\rho)) \leq E(\rho)$
	\item  It is invariant under local unitary transformations, i.e., $E(U\rho U^{\dagger}) = E(\rho)$.
\end{enumerate}

Concurrence is a well-defined measure of entanglement for two-qubit states \cite{wootters98}. The notion of concurrence traces back to the foundational contributions of Hill and Wootters \cite{hill98,wootters98}. For a bipartite pure state $\rho_{AB} = |\psi\rangle \langle \psi|$, concurrence is defined as follows:
\begin{eqnarray}
	C(\rho_{AB}) = |\langle \psi | \psi \rangle | = \sqrt{2(1 - Tr(\rho_A^2)})
\end{eqnarray}
where $\rho_A$ is the reduced density matrix of $\rho_{AB}$.\\
In computational basis, a pure two-qubit state is defined as
\begin{eqnarray}
	|\psi_{AB}^{2 \otimes 2} \rangle = \alpha |00\rangle + \beta |01\rangle + \gamma |10\rangle + \delta |11\rangle
\end{eqnarray}
where $|\alpha|^2 + |\beta|^2 + |\gamma|^2 + |\delta|^2 = 1$. In terms of these coefficients, the concurrence of a pure two-qubit state is given as
\begin{eqnarray}
	\mathcal{C}(|\psi_{AB}^{2 \otimes 2} \rangle) = 2|\alpha \delta -  \beta \gamma|
\end{eqnarray}
For a two-qubit mixed state $\rho_{AB}^{2\otimes 2}$, concurrence is defined as follows.
\begin{eqnarray}
	\mathcal{C}(\rho_{AB}^{2\otimes 2}) = max\{0, \lambda_1 - \lambda_2 - \lambda_3 - \lambda_4\} \label{concdef}
\end{eqnarray} where $\lambda_i$ are the square roots of the eigenvalues of $\rho_{AB}^{2\otimes 2} \widetilde{\rho_{AB}^{2\otimes 2}}$ and
\begin{eqnarray}
	\widetilde{\rho_{AB}^{2\otimes 2}} = (\sigma_y \otimes \sigma_y) (\rho_{AB}^{2\otimes 2})^* (\sigma_y \otimes \sigma_y)
\end{eqnarray}
with $\sigma_y = -i|0\rangle \langle 1| + |1\rangle \langle 0|$ and complex conjugate is taken under the computational basis. Concurrence vanishes for separable states, while entangled states exhibit a strictly positive value.\\
Evaluating the concurrence becomes increasingly difficult in mixed states and higher dimensional systems \cite{guhneprl2004}. For this reason, much effort has gone into computable and algebraic lower bounds, which are available for qubit--qudit systems and for bipartite systems of arbitrary dimension \cite{aggarwal2021, albevario2005}. Sharper bounds demands large numerical optimization and scale poorly with the dimension. Even then these bounds can not detect all entangled states \cite{mintert2004}.
\subsection{Randomized Measurement Protocol for PT-Moments}
We outline the randomized measurement protocol given by Elben \textit{et al.}~ for estimating PT moments of a two-qubit state $\rho_{AB}$ without reconstructing the full state \cite{elben2020}.\\
Consider a two-qubit state $\rho_{AB}$  defined on the Hilbert space $\mathcal{H}_A \otimes \mathcal{H}_B$ and prepare its $N$ identical copies. For each copy $r \in \{1,\ldots,N\}$, independently sample local unitaries
\begin{equation}
	U^{(r)} = U_1^{(r)} \otimes U_2^{(r)},
\end{equation}
with $U_1^{(r)}, U_2^{(r)} \in \mathrm{SU}(2)$ drawn independently from a unitary $3$-design on
each qubit. Apply $U^{(r)}$ to $\rho_{AB}$ and measure both qubits in the computational basis
$\{|0\rangle, |1\rangle\}$, recording the bitstring outcome
$\mathbf{k}^{(r)} = (k_1^{(r)}, k_2^{(r)}) \in \{0,1\}^2$.\\
Each run $r$ yields a local classical shadow estimator
\begin{equation}
	\hat{\rho}_{AB}^{(r)}
	= \bigotimes_{i \in \{A,B\}}
	\Bigl(3\,U_i^{(r)\dagger}\,|k_i^{(r)}\rangle\langle k_i^{(r)}|\,U_i^{(r)} - \mathbb{I}_2\Bigr).
	\label{eq:shadow}
\end{equation}
By the $1$-design property of the measurement ensemble, $\hat{\rho}_{AB}^{(r)}$ is an unbiased
estimator of $\rho_{AB}$,
\begin{equation}
	\mathbb{E}_{U,\mathbf{k}}\!\left[\hat{\rho}_{AB}^{(r)}\right] = \rho_{AB}.
\end{equation}
Here the expectation is taken jointly over the random unitaries $U^{(r)}$ and the stochastic
measurement outcomes $\mathbf{k}^{(r)}$. The prefactor $3$ and the subtracted identity arise from
inverting the depolarising channel induced by Haar averaging on a single qubit,
\begin{equation}
	\mathbb{E}_{U}\!\left[U^\dagger |k\rangle\langle k|\, U\;
	\mathrm{Tr}\!\left[|k\rangle\langle k|\,u\rho U^\dagger\right]\right]
	= \frac{\rho + \mathbb{I}_2/2}{3},
\end{equation}
so that summing over $k \in \{0,1\}$ and applying the factor of $3$ recovers $\rho$ exactly.\\
The $n$-th PT-moment is estimated from $n$-tuples of independent runs. Denoting the
single-qubit shadow for partition $i$ and run $r$ by $\hat{\rho}_i^{(r)}$, the estimators for
$n = 2$ and $n = 3$ are

\begin{equation}
	\hat{p}_2
	= \frac{1}{\binom{N}{2}} \sum_{r_1 < r_2}
	\mathrm{Tr}\!\left[\hat{\rho}_A^{(r_1),T}\hat{\rho}_A^{(r_2),T}\right]
	\mathrm{Tr}\!\left[\hat{\rho}_B^{(r_1)}\hat{\rho}_B^{(r_2)}\right],
	\label{eq:p2}
\end{equation}

\begin{equation}
	\hat{p}_3
	= \frac{1}{3!\binom{N}{3}} \sum_{r_1 \neq r_2 \neq r_3}
	\mathrm{Tr}\!\left[\hat{\rho}_A^{(r_1),T}\hat{\rho}_A^{(r_2),T}\hat{\rho}_A^{(r_3),T}\right]
	\mathrm{Tr}\!\left[\hat{\rho}_B^{(r_1)}\hat{\rho}_B^{(r_2)}\hat{\rho}_B^{(r_3)}\right],
	\label{eq:p3}
\end{equation}
where $T$ denotes matrix transpose. The superscript $T$ on partition $A$ implements the partial
transpose $\rho_{AB}^{T_A}$ entirely in classical post processing where no joint quantum operations
across copies are required. Unbiasedness of $\hat{p}_n$ is given as
\begin{equation}
	\mathbb{E}\!\left[\hat{p}_n\right]
	= \mathrm{Tr}\!\left[(\rho_{AB}^{T_A})^n\right] = p_n.
\end{equation}
It follows from the $n$-design property of the unitary ensemble, which guarantees that the
$n$-th moment of the averaged shadow tensor product reproduces $\rho_{AB}^{\otimes n}$. The
classical post-processing cost scales as $\mathcal{O}(N^n \cdot |AB|)$, where $|AB|$ denotes
the total number of qubits, and no exponentially large matrices need to be stored.
\begin{figure}
	\includegraphics[width=0.5\textwidth]{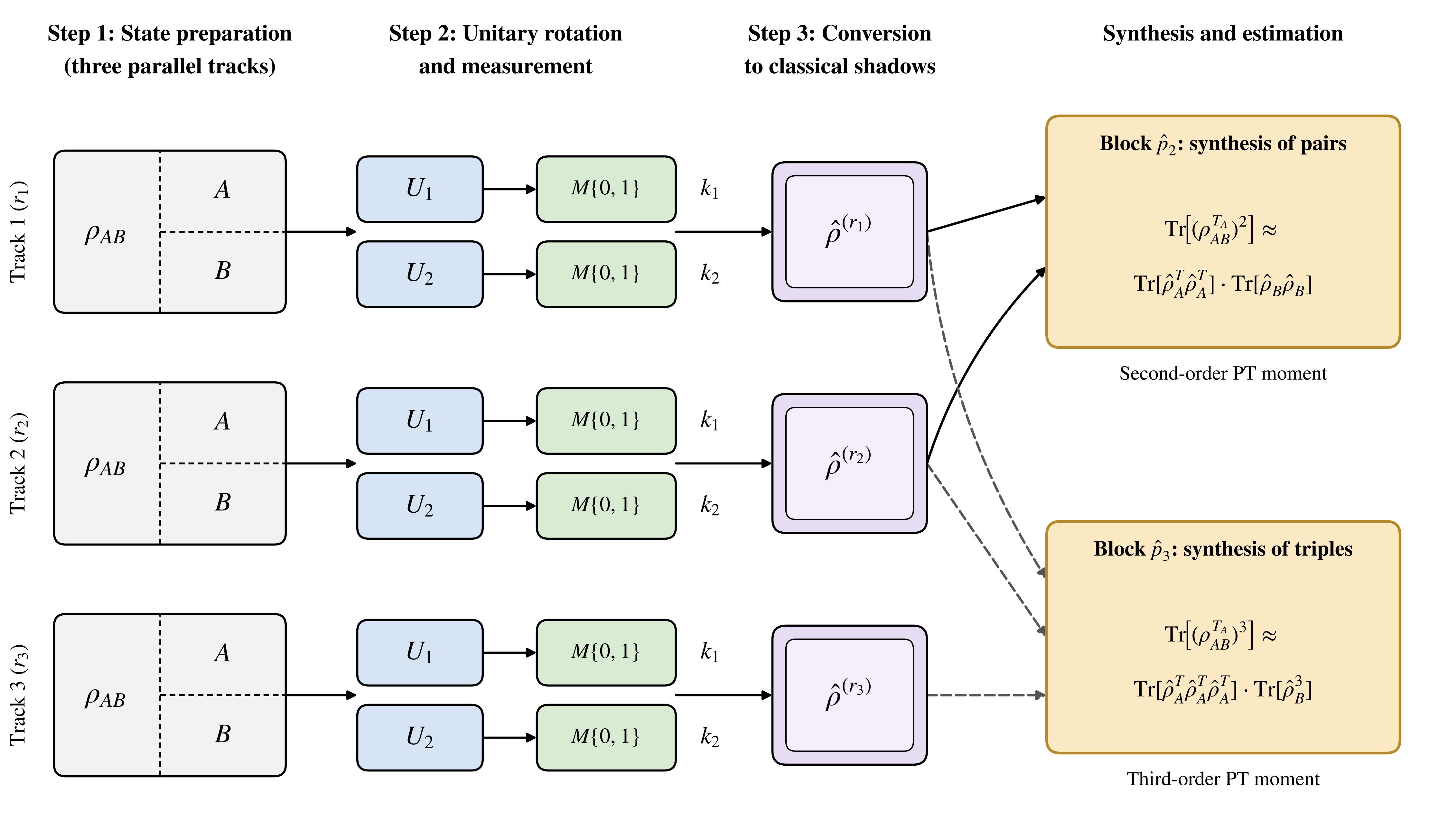}
	\caption{Workflow for estimating the second- and third-order PT moments from classical shadows. Independent copies of $\rho_{AB}$ undergo local random unitary rotations and measurements (Steps 1--2), are converted to classical shadows (Step 3), and are then combined across tracks to form unbiased estimators of $\mathrm{Tr}\big[(\rho_{AB}^{T_A})^2\big]$ and $\mathrm{Tr}\big[(\rho_{AB}^{T_A})^3\big]$.}
\end{figure}
The estimated moments $\hat{p}_2$ and $\hat{p}_3$ are used to evaluate the $p_3$-PPT criterion given in (\ref{p3ppt}). A measured violation, $\hat{p}_3 < \hat{p}_2^2$
certifies that $\rho_{AB}$ has a negative partial transpose and is therefore entangled, without reconstructing the full density matrix.

\subsection{Artificial Neural Network}
\begin{figure}[h!]
	\includegraphics[width=0.5\textwidth]{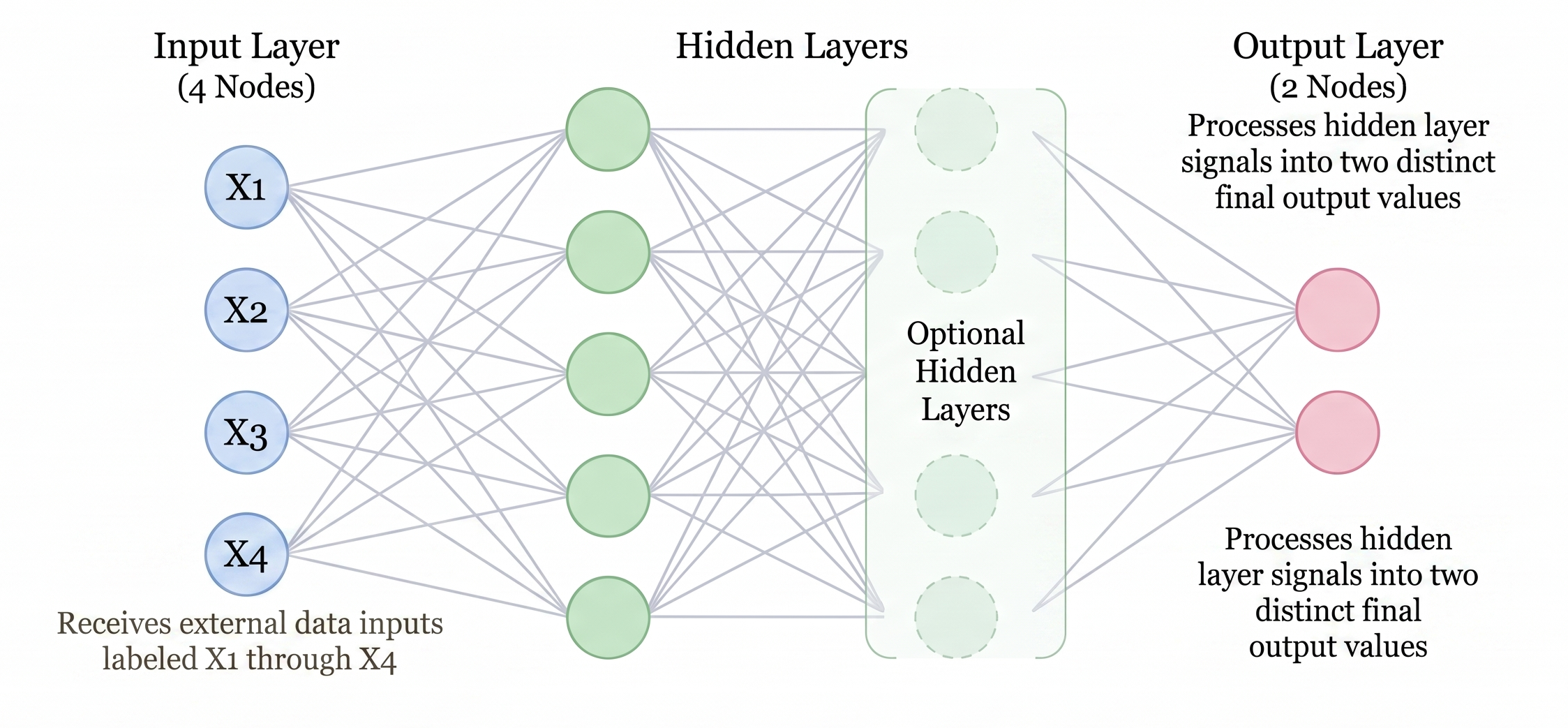}
	\caption{Schematic of a feedforward artificial neural network. The input layer (blue) receives the input features $x_1,\dots,x_4$, which are passed through one or more fully connected hidden layers (green) of neurons with nonlinear activation functions, and the output layer (red) returns the final output values. The number of nodes and hidden layers is illustrative.}
	\label{mlp}
\end{figure}

\noindent Having introduced the brief theory of quantum entanglement and measure to be quantified, we now turn to the machine learning framework used to estimate it. The idea is to treat the computation of entanglement measure as a regression problem. Given a set of numerical features extracted from a quantum state, a model is trained on states with known concurrence to predict the concurrence of unseen states. We use an artificial neural network (ANN) for this task, and we begin by describing its structure.\\
In 1943, McCulloch and Pitts introduced a mathematical model of the neurons, laying the foundation for artificial neural networks (ANNs) \cite{pitts1943}. The aim of ANN is to build machine learning systems inspired by the human brain’s bioelectrical activity. Figure \ref{mlp} illustrates a representative architecture of a supervised learning multi layer perceptron \cite{rosenbalt}. Contemporary ANNs typically comprise: (i) an input layer representing independent variables, (ii) one or more optional hidden layers for intermediate processing, (iii) weighted connections linking nodes across successive layers, and (iv) an output layer representing the dependent variable(s). In an artificial neuron, each input is first multiplied by its corresponding weight. These weighted inputs, together with a bias term, are then aggregated through a summation function. The resulting value is subsequently passed through an activation function, which determines the neuron’s output. Mathematical description of a neural network with output $\hat{y}_j$ is given as follows:
\begin{eqnarray}
	\hat{y}_j = f\left(\sum_i w_{ij} x_i\right)
\end{eqnarray}
where $x_i$ represent $i$th input features, $w_{ij}$ are the weights and $f$ is the activation function.\\
Information processing within the network begins with data entry at the input units and proceeds sequentially through successive layers until reaching the output units. ANNs are useful in many areas like modeling, classification, pattern recognition, and prediction \cite{bishop94}. The following four error metrics  are commonly used for evaluating the performance of a regression model: (i) Mean Squared Error (MSE); (ii) Root Mean Squared Error ($\mathrm{RMSE}$); (iii) Mean Absolute Error (MAE); (iv) $R^2$ score.
\begin{eqnarray}
	\mathrm{MSE} &=& \frac{1}{N}\sum_{i=1}^n (y_i - \hat{y_i})^2 \\
	\mathrm{RMSE} &=& \sqrt{\frac{1}{N}\sum_{i=1}^n (y_i - \hat{y_i})^2} \\
	\mathrm{MAE} &=& \frac{1}{N}\sum_{i=1}^n |(y_i - \hat{y_i})|\\
	R^2 &=& 1 - \frac{\sum_{i=1}^n (y_i - \hat{y_i})^2}{\sum_{i=1}^n (y_i - \overline{y})^2}
\end{eqnarray}
where $N$ is the total number of observations; $y_i$ and $\hat{y}_i$, respectively, are the actual and the predicted values of the target variable; and $\overline{y}$ is the mean of actual values of the target variable.

\section{Quantification of Entanglement in Two-qubit system}
In this section, we discuss our framework for estimating the concurrence of two-qubit states using artificial neural network.
Firstly, we construct a training dataset with PT moments as the input features and concurrence as the target variable. Then we test the performance of our ANN model using few unknown (to the ANN model) family of states. We observe that the PT moment based features are efficient in quantification of entanglement significantly.

\subsection{Dataset generation}
 Our first step is to construct a comprehensive and unbiased dataset of quantum states. We generate density matrices with a  controlled distribution of three parameters: (i) density matrix rank, (ii) amount of entanglement (measured via concurrence), and (iii) state purity. We consider two-qubit density matrices $\rho_{AB}$ defined on the Hilbert space $\mathcal{H}^2 \otimes \mathcal{H}^2$. These are $4\times 4$ complex valued matrices in the space $\mathbb{C}^{4 \times 4}$ with possible ranks $r \in \{1,2,3,4\}$. Rank of matrix is defined as the number of non zero singular values of that matrix. For each rank $r$, two-qubit states are generated using the spectral decomposition:
	$\rho_{AB} = U \Sigma U^{\dagger}$
where $U$ is a Haar random unitary matrix sampled uniformly from the unitary group $U(4)$, and $\Sigma$ is a diagonal matrix containing $r$ non-zero eigenvalues and $4 - r$ zero eigenvalues. The non-zero eigenvalues are sampled from a Dirichlet distribution to ensure normalization and variability.
For each rank $r$, we generate 6000 entangled states with concurrence uniformly distributed over the interval $(0,1]$. To achieve this, the concurrence range is divided into bins of equal width:
\begin{eqnarray}
	(0,1] = \cup_{i=1}^{N_b} (C_i, C_{i+1})
\end{eqnarray}
where $N_b$ denotes the number of bins. For each bin, equal number of states are generated using rejection sampling.
Firstly, a candidate state $\rho_{AB}$ rank $r$ is generated and then using (\ref{concdef}) its concurrence $C(\rho_{AB})$ is computed. The state is accepted if  the partial transpose $\rho_{AB}^{T_B}$ has at least one negative eigenvalue (NPT condition) with $C_i < C(\rho_{AB}) < C_{i+1}$. This approach ensures that the dataset has a uniform coverage of the entanglement spectrum with the inclusion of both weakly and strongly entangled states resulting in balanced regression targets. 
For each rank, 4000 separable states are generated. Since for two-qubit systems the Positive Partial Transpose (PPT) criterion is both necessary and sufficient for separability, we construct separable states as convex mixtures of product states $|\psi_i^{A/B}\rangle$ :
\begin{eqnarray}
	\rho_{AB} = \sum_{i=1}^r p_i|\psi_i^{A} \otimes \psi_i^{B} \rangle \langle \psi_i^{A} \otimes\psi_i^{B}| 
\end{eqnarray}
where $ 0 \leq p_i \leq 1$ and $\sum_i p_i =1$.\\
In addition to rank and concurrence control, we construct a separate dataset of $2 \times 10^4$ two-qubit states with uniformly distributed purity.
The purity interval $[1/4,1]$ is divided into equal bins, and states are generated via rejection sampling to ensure uniform coverage across purity values. This dataset includes pure product states (high purity) and mixed separable states (low to intermediate purity). This provides a complementary distribution capturing classical correlations and mixedness.\\
Next, we generate $4\times10^{4}$ labelled two-qubit density matrices from four subsets: (i) $10^{4}$ Haar-random pure product states $|\psi_A\rangle\otimes|\psi_B\rangle$, obtained by normalizing complex Gaussian vectors; 
(ii) $10^{4}$ Bell-diagonal states with randomly drawn weights on the four Bell states; and (iii) $2\times10^{4}$ general mixed states drawn from the Hilbert--Schmidt (Ginibre) ensemble, $\rho_{AB}=GG^{\dagger}/\mathrm{Tr}(GG^{\dagger})$, retained only if Wootters' concurrence given in (\ref{concdef}) satisfies $0<\mathcal{C}(\rho_{AB})<1$. Using PPT criteria, each state is labeled entangled ($y=1$) if the smallest eigenvalue of its partial transpose is below $-10^{-10}$ (a numerical tolerance), and separable ($y=0$) otherwise. 
All these datasets are concatenated and randomly shuffled, and each state is stored as a $4\times4$ complex matrix with its binary label. The full dataset comprises of $10^5$ two-qubit states. Each state is labelled as 0 for separable (or PPT) and 1 for entangled (or NPT) using the PPT criterion.\\

\subsection{Feature Selection from Randomized Measurements}
\begin{figure*}[!htbp]
 	\centering
 	\includegraphics[width=\textwidth]{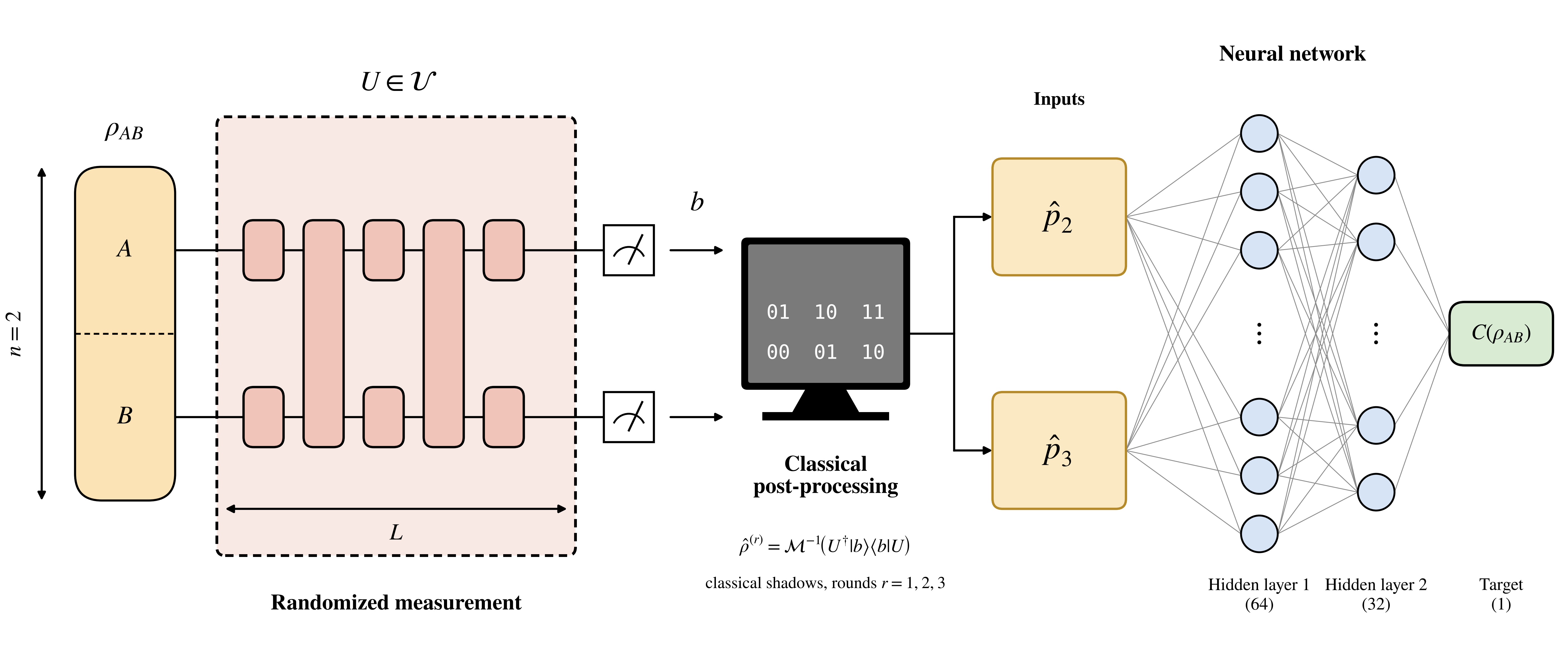}
 	\caption{Pipeline for estimating the second and third order PT moments $\hat p_2$ and $\hat p_3$ from randomized measurements on $\rho_{AB}$,
 		followed by a neural network (hidden layers of 64 and 32 neurons) that
 		predicts the target value of the bipartite concurrence for the state $\rho_{AB}$.}
 	\label{fig:pipeline}
 \end{figure*}

Now our task is to select a set of physically meaningful and computationally efficient features from the density matrices representing the two-qubit states. Rather than using the full complex-valued matrix, which introduces redundancy and increases dimensionality, we adopt a reduced set of real-valued feature vectors that are capable of capturing the essential quantum correlations and local properties. Each feature vector contains the second, third and fourth order moments of the partially transposed matrix corresponding to the two-qubit state. For the two-qubit state $\rho_{AB}$, the feature set $\mathcal{F}_1^{2 \otimes 2}$ is defined as follows:
\begin{eqnarray}
	\mathcal{F}_1^{2 \otimes 2} = \{p_2, p_3, p_4\} \; \text{where} \; p_k = Tr[(\rho_{AB}^{T_B})^k].
\end{eqnarray}
Note that the first order moment $p_1 = Tr[(\rho_{AB}^{T_B})] = 1$ and $p_2 = Tr[(\rho_{AB}^{T_B})^2] = Tr[\rho_{AB}^2]$ represents the purity of the state.\\
 This feature selection strategy preserves the relevant information required for the quantification of entanglement while reducing computational complexity and improving training stability. Additionally, all features are normalized prior to training to ensure comparable scaling and to facilitate efficient convergence of the neural network. \\
 Figure~\ref{fig:pipeline} summarizes our approach. The unknown bipartite state $\rho_{AB}$ is first probed with randomized measurements: random unitaries $U$ drawn from an ensemble $\mathcal{U}$ are applied to the system, and each run is followed by a projective measurement in the computational basis, producing a bitstring $b$. Repeating this procedure yields a set of classical snapshots $\hat{\rho}^{(r)} = \mathcal{M}^{-1}\!\left(U^\dagger |b\rangle\langle b| U\right)$, where $\mathcal{M}$ is the measurement channel associated with $\mathcal{U}$. From these classical shadows, we estimate the PT moments $\hat{p}_2$ and $\hat{p}_3$ by combining snapshots from independent rounds, which ensures unbiased estimators of the higher-order moments. The estimated moments are then used as input features to a feedforward neural network with two hidden layers of 64 and 32 neurons, trained to predict the concurrence measure of entanglement $C(\rho_{AB})$. In this way, the network learns to map the experimentally accessible moments to a quantitative estimate of entanglement, including in the region where the $p_3$-PPT criterion alone is inconclusive.

\subsection{Model Architecture and Performance Metrics}
\begin{figure}[h!]
	\includegraphics[width=0.5\textwidth]{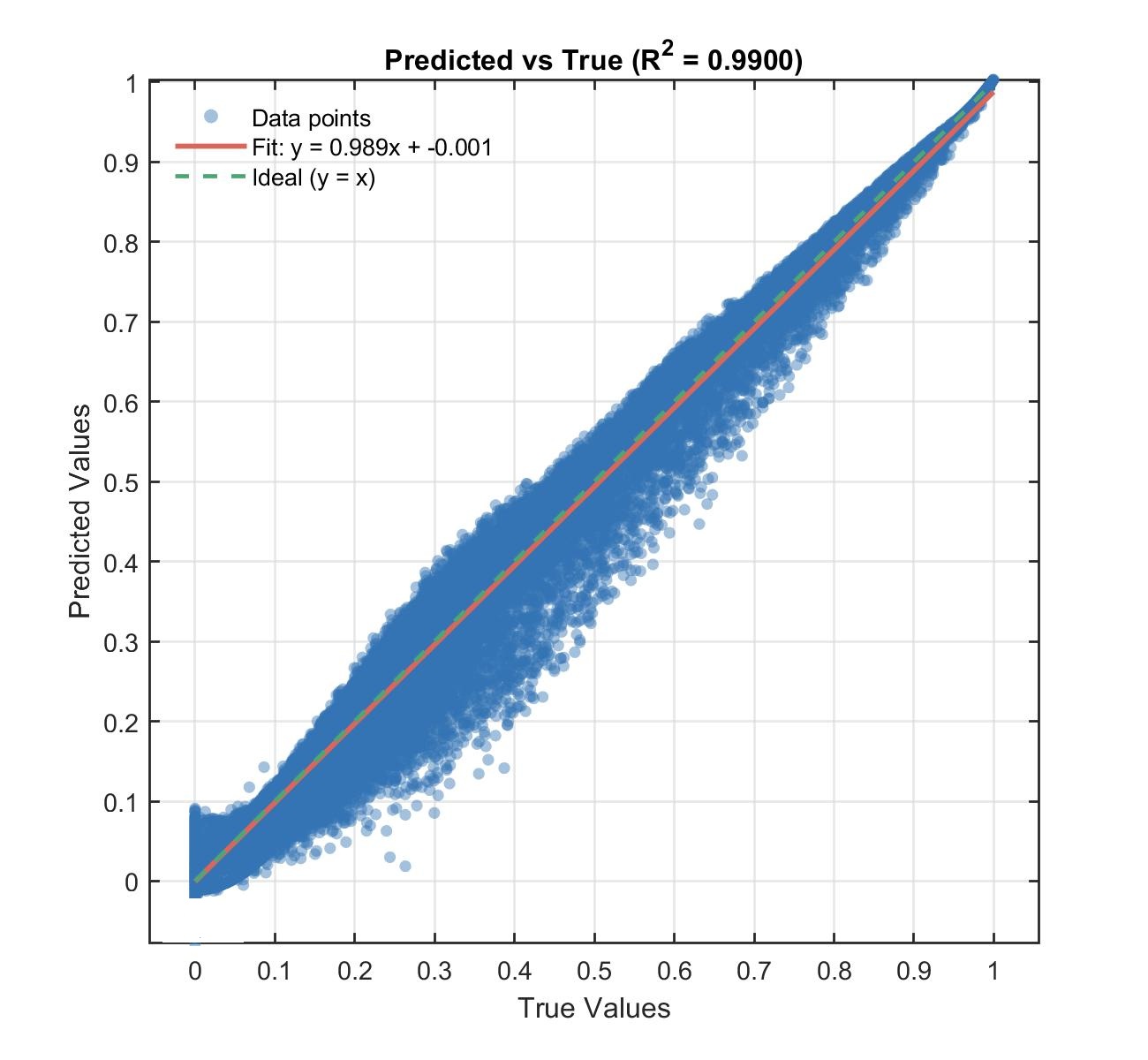}
	\caption{Predicted versus true values of the bipartite concurrence for the two-qubit test states.. Each point (blue) represents a two-qubit state. The dashed green line is the ideal prediction, $y=x$, and the solid red line is a linear fit to the data, $y = 0.989\,x - 0.001$.}
	\label{reg2fig}
\end{figure}

\noindent To model the nonlinear relationship between two-qubit states and their entanglement properties, we employ a feedforward artificial neural network (ANN). It is implemented in MATLAB using the Neural Network Toolbox. Given the input feature matrix $X \in R^{n \times d}$ and the target vector $T \in R^{n \times 1}$ where $n$ denotes the number of samples and $d$ denotes the number of features, both are normalized using min-max scaling. The input feature matrix for the feature set $\mathcal{F}_1^{2 \otimes 2}$, is defined as follows:
\begin{eqnarray}
	X = \begin{bmatrix}
		f^{(1)} \\
		f^{(2)} \\
		. \\
		. \\
		. \\
		f^{(n)}
	\end{bmatrix} \; \text{and} \;\;
	T = \begin{bmatrix}
		\mathcal{C}^{(1)} \\
		\mathcal{C}^{(2)} \\
		. \\
		. \\
		. \\
		\mathcal{C}^{(n)}
		\end{bmatrix}
\end{eqnarray}
where $f^{(k)} = (p_2^{(k)}, p_3^{(k)}, p_4^{(k)})$ denotes the feature vector and $\mathcal{C}^{(k)} = \mathcal{C}(\rho_{AB}^{(k)})$ denotes the concurrence (target value) corresponding to the $k$th sample of the two-qubit state.
The neural network consists of an input of $d$ neurons (feature dimension), two hidden layers (64 and 32 neurons, respectively), and the output layer representing the concurrence values. The two hidden layers are trained with the Levenberg–Marquardt algorithm and minimal regularization.\\
The performance of the proposed model has been evaluated using standard regression metrics to assess the accuracy of concurrence prediction. Specifically, the mean squared error (MSE) and root mean squared error (RMSE) were computed to quantify the average magnitude of prediction errors. In addition, the coefficient of determination $R^2$ has been used to measure the proportion of variance in the true concurrence values explained by the model. The $R^2$ metric provides a normalized measure of goodness of fit, with values closer to one indicating higher predictive accuracy. To further validate model generalization, performance was assessed on both validation and independent test datasets. Visual evaluation has also been conducted using regression plots comparing predicted and true concurrence values, as well as residual analysis to detect systematic deviations. Together, these metrics provide an assessment of model accuracy, robustness, and generalization capability. With the features set, $\mathcal{F}_1^{2 \otimes 2}$ the model achieved an $R^2 = 0.99$, MSE = 0.000763, and RMSE =  0.027617 (Refer to Table \ref{tab:mytable}) on the test dataset demonstrating strong predictive capability. Fig-\ref{reg2fig} shows the predicted versus true concurrence, with points lying close to the ideal $y = x$ line, indicating strong agreement.
To identify which PT moment(s) carry the most information about the entanglement, we trained and evaluated the network for every non-empty combination of the three features $p_2$, $p_3$ and $p_4$. This gives seven input configurations and the resulting performance metrics for each combination is listed in Table~\ref{tab:mytable}.

\begin{table}[htbp]
	\caption{Model performance metrics for different combinations of PT moment based input features.}
	\label{tab:mytable}
	\renewcommand{\arraystretch}{1.5}
	\begin{ruledtabular}
		\begin{tabular}{ccccc}
			Feature set & Features & $R^2$ & MSE & RMSE  \\
			\hline
			$\mathcal{F}_1^{2 \otimes 2}$ &\textbf{$p_2, p_3, p_4$} &  \textbf{0.990059} & \textbf{0.000763} & \textbf{0.027617} \\
			$\mathcal{F}_2^{2 \otimes 2}$ & $p_2, p_3$  & 0.982248 & 0.001362 & 0.036906 \\
			$\mathcal{F}_3^{2 \otimes 2}$ & $p_2, p_4$  & 0.980801 & 0.001473 & 0.03838  \\
			$\mathcal{F}_4^{2 \otimes 2}$ &	$p_3, p_4$  & 0.832908 & 0.01282  & 0.113225 \\
			$\mathcal{F}_5^{2 \otimes 2}$ & $p_4$  & 0.412665 & 0.045063 & 0.21228  \\
			$\mathcal{F}_6^{2 \otimes 2}$ & $p_3$ & 0.403914 & 0.045734 & 0.213855 \\
			$\mathcal{F}_7^{2 \otimes 2}$ & $p_2$ & 0.393081 & 0.046565 & 0.21579  \\
		\end{tabular}
	\end{ruledtabular}
\end{table}
Among the seven configurations, the combination of all three PT moments $p_2, p_3, p_4$ gives the best performance, but the improvement over the feature set 	$\mathcal{F}_2^{2 \otimes 2}$ comprising $p_2, p_3$ is marginal. 
This indicates that the second and third ordered PT moments $p_2$ and $p_3$ already contain almost all the information the network needs to estimate the entanglement, while $p_4$ adds only a small amount. Therefore, to reduce the number of measurements, estimation of  $p_2$ and $p_3$ is a sufficient choice with only a small loss in accuracy.

\subsubsection*{Illustrations}
\noindent The results above were obtained on states drawn from the same distribution as the training data. A more stringent test of a model is whether it also works on states that it has not explicitly seen in any form during training. To examine this, we apply the trained network, with the feature set  $\mathcal{F}_1^{2 \otimes 2}$, to two independent datasets of two-qubit states. Neither dataset was used for training or validation, and in both cases the target values were computed in the same way as for the training data using (\ref{concdef}).
\begin{example}
Isotropic states are defined as convex mixtures of a maximally entangled Bell state and the maximally mixed state.
Consider the two-qubit isotropic states defined as follows \cite{zhao2010}:
\begin{eqnarray}
\rho_f =	(1-f)\frac{\mathbb{I}_4}{4}  + f |\psi^+\rangle \langle \psi^+| \label{isodef}
\end{eqnarray}
where $0\leq f \leq 1$; $|\psi^+\rangle = \frac{1}{\sqrt{2}}\left(|00\rangle + |11\rangle\right)$ and $\mathbb{I}_4/4$ is the maximally mixed two-qubit state. By varying $f$, the state $\rho_f$ spans from separable for $f \in [0, 1/3]$ to highly entangled $(1/3,1]$. The state parameter $f$ is sampled uniformly over a specified interval to ensure even coverage of the entanglement spectrum. For each value of $f$, the corresponding density matrix is constructed analytically, guaranteeing physical validity (Hermiticity, unit trace, and positive semidefiniteness). Labels are assigned using the PPT criterion, and concurrence values are computed to serve as regression targets. This dataset provides a controlled benchmark for evaluating model performance across a continuous and well-understood family of quantum states. Figure~\ref{isofig} compares the predicted and exact values of concurrence for the state $\rho_f$ The network reproduces the overall behavior of the exact curve, increases monotonically, and reaches its maximum at $f = 1$. The agreement is quantified by $R^{2}=0.995$ and $\mathrm{RMSE}=0.03$. Since none of these states were used in training, this result shows that the network generalizes to the family of isotropic states with an accuracy comparable to that obtained for the training distribution.
\begin{figure}[h!]
	\includegraphics[width=0.5\textwidth]{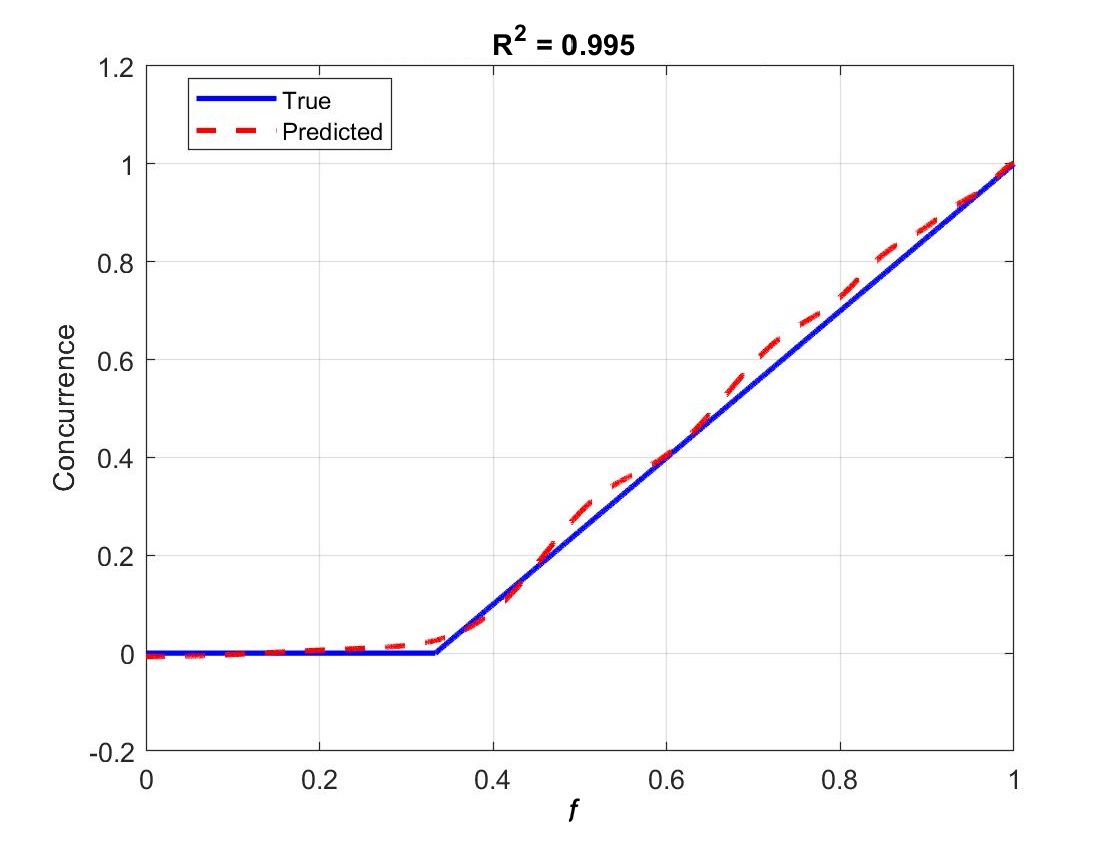}
	\caption{The red and blue curves respectively represent the true and predicted value of the concurrence using $\mathcal{F}_1^{2 \otimes2}$ for the  Isotropic states given in (\ref{isodef}).}
	\label{isofig}
\end{figure}
\end{example}

\begin{example}
	Consider the family of two-qubit states $\rho(r,s,t)$ defined in \cite{rudolph2003}. For $r = \frac{1}{4}$ and $s = \frac{1}{2}$, the state is given as follows \cite{shrutipra23}.
	\begin{eqnarray}
		\rho_t =
		\begin{pmatrix}
			5/8 & 0 & 0 & t/2 \\
			0 & 0 & 0 & 0 \\
			0 & 0 & 1/8 & 0 \\
			t/2 & 0 & 0 & 1/4
		\end{pmatrix} \; \text{with} \;\; |t| \leq \frac{\sqrt{5}}{2\sqrt{2}} \approx 0.79
		\label{ruddef}
		\end{eqnarray}
	By PPT criteria, $\rho_t$ is entangled for $t \neq 0$.
	Figure-\ref{p3ppt_rud} shows that the $p_3$-ppt criteria defined in (\ref{p3ppt}) fails to detect the NPT states lying in the range $|t| \leq \frac{1}{4} \sqrt{-12 + \sqrt{187}} \approx 0.3235$.\\
	\begin{figure}[h!]
	\includegraphics[width=0.5\textwidth]{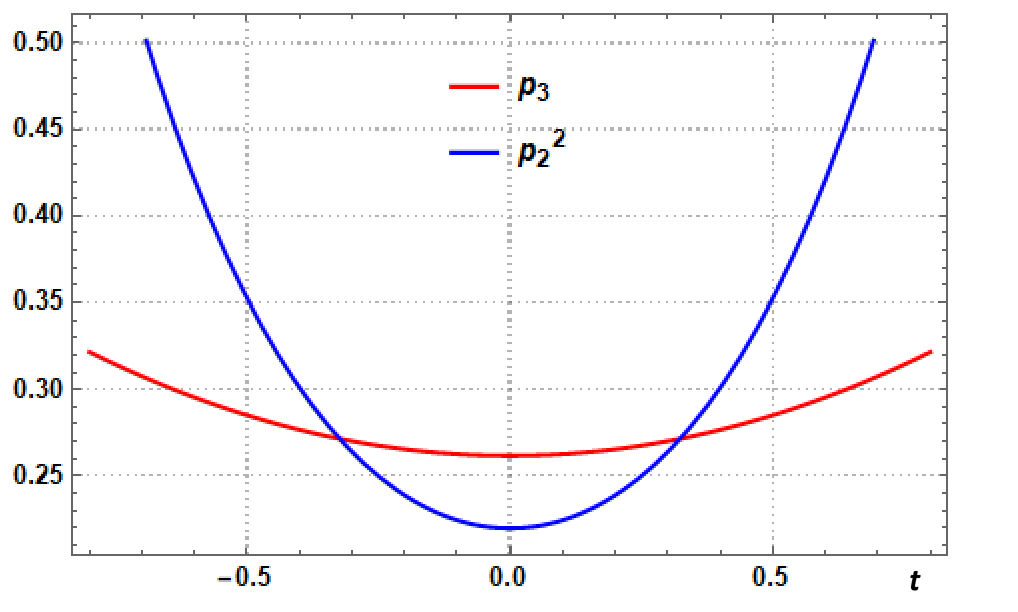}
	\label{p3ppt_rud}
	\caption{The red and blue curves respectively represent lhs and rhs of the inequality given in (\ref{p3ppt}) for the state $\rho_t$. The $x$-axis represents the state parameter $t$. The violation of inequality for $|t| > 0.3235$ indicates that the states lying in this region are detected by $p_3$-PPT criteria.}
	\end{figure}
	\noindent Figure~\ref{rud_f1} shows the predicted and exact concurrence for the family of states defined in Eq.~(\ref{ruddef})] as a function of the parameter $t \in [-0.79,\,0.79]$. The exact concurrence is symmetric in $t$, vanishes at $t=0$, and increases linearly with $|t|$ on both sides. The network reproduces this V-shaped behavior, including the symmetry about $t=0$ and the growth of the concurrence with $|t|$, and the overall agreement is characterized by $R^{2}=0.942$. The two curves are closest around $|t|\approx 0.4$, where they cross. The deviations are largest in two regions. Near $t=0$ the exact curve has a sharp kink, which the predicted curve rounds off, so that the network slightly underestimates the concurrence for small $|t|$. At the largest values of $|t|$ the network also underestimates the concurrence, reaching about $0.69$ where the exact value is about $0.79$. Both effects are typical of a smooth function approximator fitted to a non-differentiable target and are likely to be strongest at the edge of the parameter range, where there are fewer training examples of the corresponding kind. It is interesting to note here that the PT moments based $p_3$-PPT criteria is unable to detect the entangled states lying in the region $|t| \leq 0.3235$. Our results indicate that PT moments have the potential to quantify entanglement in the region that the moment-based $p_3$-PPT criterion cannot detect.
	\begin{figure}[h!]
		\includegraphics[width=0.5\textwidth]{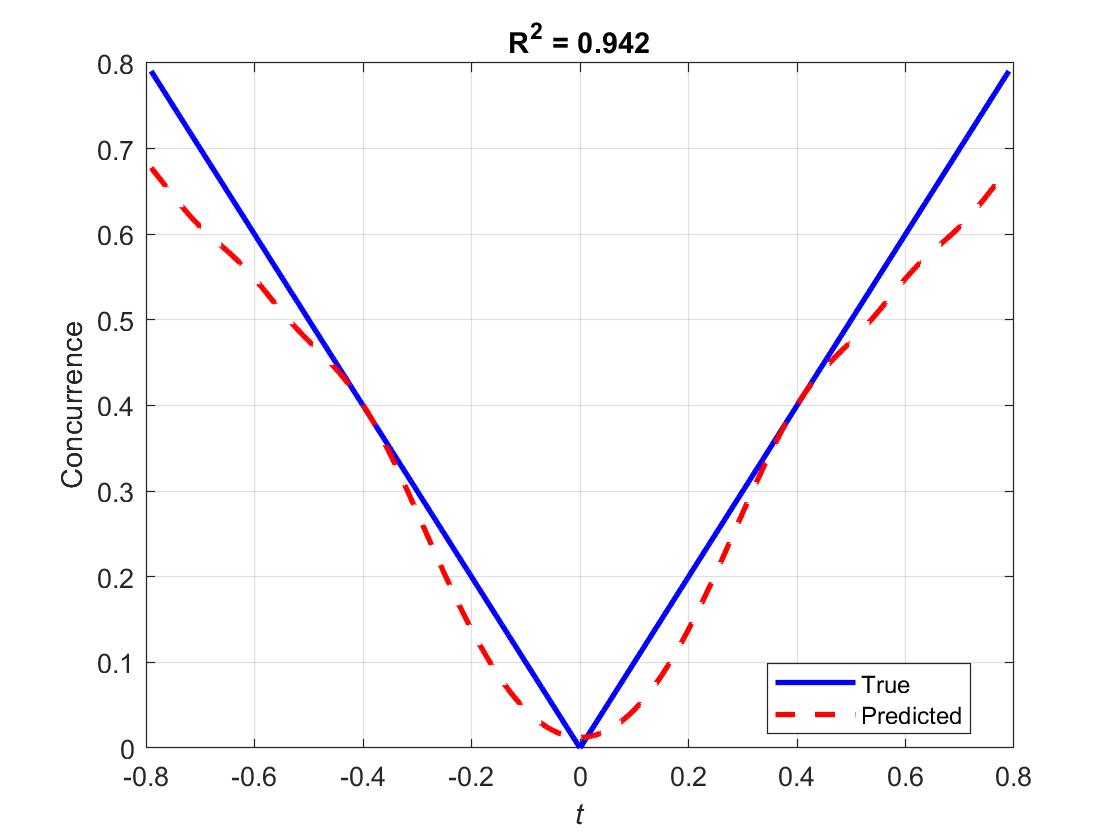}
		\label{rud_f1}
		\caption{Predicted (dashed red) and exact (solid blue) concurrence as a function of the state parameter $t$ for the family of states $\rho_t$, for $N=10^4$ states not used in training. The network reproduces the V-shaped dependence on $t$, with the largest deviations near $t=0$ and at the ends of the range.}
	\end{figure}
\end{example}
	
\subsection{Comparison and Emperical Evaluation}
\noindent We further benchmark our approach against existing entanglement features from the literature, applying them to our model, and find that our approach performs favorably. 
Recently, Pan et al trained an artificial neural network using expectation values of Pauli operators as input features \cite{pan2024}. For a two-qubit state $\rho_{AB}$, these are the two body correlators
\begin{eqnarray}
	t_{ij} = \langle \sigma_i \otimes \sigma_j \rangle = \mathrm{Tr}\left[(\sigma_i \otimes \sigma_j)\, \rho_{AB}\right],
\end{eqnarray}
where $i,j \in \{x,y,z\}$ and $\sigma_x$, $\sigma_y$, $\sigma_z$ are the Pauli matrices. These quantities form the correlation matrix $T = (t_{ij})$ in the Bloch representation of $\rho_{AB}$, and they can be estimated directly from local Pauli measurements on the two qubits, which makes them experimentally convenient. Pan et al compared the following two feature sets on their ANN model:
\begin{eqnarray}
	\mathcal{P}_1^{2 \otimes 2} &=& \{t_{xx}, t_{xy}, t_{xz}, t_{yx}, t_{yy}, t_{yz}, t_{zx}, t_{zy}, t_{zz}\}, \\
	\mathcal{P}_2^{2 \otimes 2} &=& \{t_{xx}, t_{xy}, t_{xz}, t_{yy}, t_{yz}, t_{zz}\}.
\end{eqnarray}
Here $\mathcal{P}_1^{2 \otimes 2}$ contains all nine expectation values, while $\mathcal{P}_2^{2 \otimes 2}$ is a reduced set of six. It was found that $\mathcal{P}_1^{2 \otimes 2}$ gave higher prediction accuracy than $\mathcal{P}_2^{2 \otimes 2}$ \cite{pan2024}. Table-\ref{tab:rmse_r2_pauli} compares the ANN performance of the two feature sets $\mathcal{P}_1^{2 \otimes 2}$ and $\mathcal{P}_2^{2 \otimes 2}$ on our sample of two-qubit states. The results suggests the supremacy of feature set $\mathcal{P}_1^{2 \otimes 2}$ over $\mathcal{P}_2^{2 \otimes 2}$ on our model as well as the supremacy of moment based features over pauli expectation values. 
\begin{table}[htbp]
	\centering
	\caption{$R^2$, MSE and RMSE  values for the feature sets $\mathcal{P}_1^{2 \otimes 2}$ and $\mathcal{P}_2^{2 \otimes 2}$ for the two-qubit states.}
	\label{tab:rmse_r2_pauli}
	\renewcommand{\arraystretch}{1.3}
	\begin{ruledtabular}
		\begin{tabular}{c c c c}
		Feature set & $R^2$ & MSE & RMSE  \\
			\hline
		 $\mathcal{P}_1^{2 \otimes 2}$ & 0.9656 & 0.002611 & 0.051103 \\
		 $\mathcal{P}_2^{2 \otimes 2}$ & 0.8891 & 0.008427 & 0.091801
		\end{tabular}
	\end{ruledtabular}
\end{table}

\noindent Now we compare the performance metrics of PT moments and Pauli measurements feature sets for families of two-qubit states $\rho_f$ and $\rho_t$ defined in (\ref{isodef}) and (\ref{ruddef}), respectively.
\begin{table}[htbp]
	\centering
	\caption{RMSE and $R^2$ values for the feature sets $\mathcal{F}_1^{2 \otimes 2}$ and $\mathcal{P}_1^{2 \otimes 2}$ for the states $\rho_f$ and $\rho_t$.}
	\label{tab:rmse_r2}
	\renewcommand{\arraystretch}{1.5}
	\begin{ruledtabular}
	\begin{tabular}{c c c c c}
		State & Feature set & $R^2$ & MSE & RMSE  \\
		\hline
		\multirow{2}{*}{$\rho_f$} & $\mathcal{F}_1^{2 \otimes 2}$ & 0.995 & 0.000912 & 0.030195 \\
		& $\mathcal{P}_1^{2 \otimes 2}$ & 0.986 & 0.001607 & 0.040091 \\
		\hline
		\multirow{2}{*}{$\rho_t$} & $\mathcal{F}_1^{2 \otimes 2}$ & 0.942 &  0.003031 & 0.055054 \\
		& $\mathcal{P}_1^{2 \otimes 2}$ & 0.809 & 0.009932 & 0.099659 \\
	\end{tabular}
	\end{ruledtabular}
\end{table}
The results in Table \ref{tab:rmse_r2_pauli} and \ref{tab:rmse_r2} demonstrate that our approach based on PT moments outperforms the existing method using pauli operator measurements reported in the literature. \\

The aim of our work is the accurate estimation of the concurrence measure of quantum entangled states. However, the factors that drive it are numerous and often interdependent. Artificial neural networks (ANNs) have been widely used for such regression problems because they can model complex non-linear relationships without prior assumptions about their form \cite{hornik1989}. However, ANNs act as black boxes, and their performance depends strongly on which input features are supplied. Identifying the most informative inputs improves interpretability, reduces data collection and computational cost, and helps clarify the underlying mechanisms \cite{peng2005}. Now, we evaluate the relative contribution of these feature sets to predict the bipartite concurrence using mutual information, which is a model independent measure of statistical dependence that captures both linear and non-linear relationships \cite{kraskov2004}. The analysis is based on our independent sample dataset of two-qubit states. The main contributions of this analysis are: (i) a ranking of individual features by their dependence on the bipartite concurrence, and (ii) a comparison of the information carried by each feature set $\mathcal{F}_1^{2 \otimes 2}$ and $\mathcal{P}_1^{2 \otimes 2}$.\\ 
Mutual Information (MI) is an entropy based measure of dependency between two random variables. Let $X$ and $Y$ be two random variables with joint probability mass function $p(x,y)$ and marginal probability mass functions $p(x)$ and $p(y)$. The mutual information $MI(X;Y)$ is defined as the relative entropy between joint distribution and product distribution $p(x) p(y)$, i.e., 
\begin{eqnarray}
	MI(X;Y) &=& H(X) - H(X|Y) \nonumber \\
	&=& \sum_{x \in X} \sum_{y \in Y} p(x,y) \log{\frac{p(x,y)}{p(x) p(y)}}
\end{eqnarray}
where $H(X) = -\sum_{x \in X} p(x) \log{p(x)}$ denotes the entropy of the random variable $X$; and   $H(X|Y) = -\sum_{x \in X} \sum_{y \in Y} p(x,y) \log{p(x|y)}$ is the conditional entropy of $X$ given $Y$.\\

\begin{table}[h!]
	\centering
	\caption{Feature ranking by mutual information (MI, in nats) with the target variable (bipartite concurrence), computed using 10-bin quantile discretization on the full dataset. Features are grouped as  $\mathcal{F}_1^{2 \otimes 2}$  and $\mathcal{P}_1^{2 \otimes 2}$.}
	\label{tab:mi}
	\renewcommand{\arraystretch}{1.3}
	\begin{ruledtabular}
		\begin{tabular}{clcc}
			Rank & Feature & Feature set & MI (nats) \\
			\hline
			1 & $p_2$ & $\mathcal{F}_1^{2 \otimes 2}$ & 0.3926 \\
			2 & $p_4$ & $\mathcal{F}_1^{2 \otimes 2}$ & 0.3456 \\
			3 & $p_3$ & $\mathcal{F}_1^{2 \otimes 2}$ & 0.3384 \\
			4 & $t_{xz}$ & $\mathcal{P}_1^{2 \otimes 2}$ & 0.1276 \\
			5 & $t_{zy}$ & $\mathcal{P}_1^{2 \otimes 2}$ & 0.1260 \\
			6 & $t_{yz}$ & $\mathcal{P}_1^{2 \otimes 2}$ & 0.1259 \\
			7 & $t_{zx}$ & $\mathcal{P}_1^{2 \otimes 2}$ & 0.1247 \\
			8 & $t_{xy}$ & $\mathcal{P}_1^{2 \otimes 2}$ & 0.1247 \\
			9 & $t_{yz}$ & $\mathcal{P}_1^{2 \otimes 2}$ & 0.1235 \\
			10 & $t_{zz}$ & $\mathcal{P}_1^{2 \otimes 2}$ & 0.0630 \\
			11 & $t_{yy}$ & $\mathcal{P}_1^{2 \otimes 2}$ & 0.0628 \\
			12 & $t_{xx}$ & $\mathcal{P}_1^{2 \otimes 2}$ & 0.0625 \\
		\end{tabular}
	\end{ruledtabular}
\end{table}

Mutual information analysis in Table-\ref{tab:mi} showed that the three partial moments exhibited stronger dependence on the bipartite concurrence than Pauli operator expectation values. The mean MI of the feature set  $\mathcal{F}_1^{2 \otimes 2}$  is 0.35885 nats, compared with 0.10454 nats for the feature set  $\mathcal{P}_1^{2 \otimes 2}$. The highest ranked features overall are the even ordered PT moments $p_2$ and $p_4$. The higher MI of PT moments based features indicates that these variables share more information with the concurrence than pauli expectation values do, supporting our framework for two-qubit states. Because MI measure is independent of the model and is computed from the data alone, this ranking does not depend on the choice of ANN architecture or training. It is to note that MI does not capture interactions between features or redundancy within a feature set, so the lower scores of the feature set $\mathcal{P}_1^{2 \otimes 2}$ do not imply that pauli expectation values are non informative when used jointly.

\section{Three-qubit system}
This section focuses mainly on the performance of the neural network on three-qubit systems without noise. Here, we estimate the genuine multipartite
entanglement~(GME) concurrence of arbitrary three-qubit pure states from a set of features based on PT moments. First, we construct a structured dataset to uniformly populate the three-qubit pure states in the full range of GME concurrence.
This representation include all relevant entanglement classes under stochastic local operations and classical communication~(\textsc{slocc}). A feedforward artificial neural network with three hidden layers is trained with PT moments as input features. The approach requires
substantially fewer measurements than full quantum state tomography and offers a practical route to entanglement quantification on current experimental platforms.\\
\noindent Let us first understand the structure of entanglement when more than two parties are involved. It has been found that several inequivalent entanglement classes exist in multipartite quantum systems. Due to this understanding the structure of these states becomes more complicated. Dur, Vidal and Cirac separated all three qubit states into four distinct classes: Fully separable, three biseparable classes, W class and Greenberger-Horne-Zeilinger (GHZ) class of states \cite{vidal00}. The three qubit states in W and GHZ class are called genuine entangled states. 

\begin{figure}[h!]
	\includegraphics[width=0.5\textwidth]{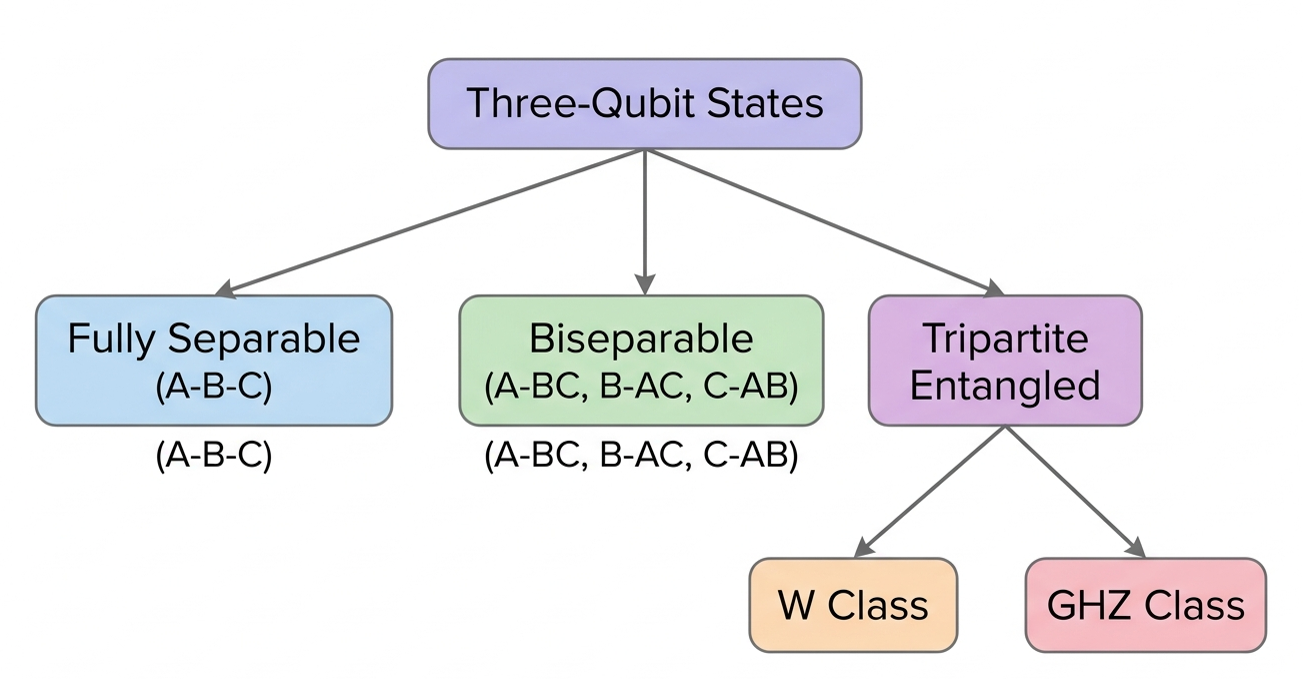}
	\label{three_qub_diag}
	\caption{Classification of three qubit pure states}
\end{figure}

The GHZ and W states in a three-qubit system are represented as follows in the computational basis:
\begin{eqnarray}
	|GHZ_3\rangle &=& \frac{1}{\sqrt2} (|000\rangle +|111\rangle) \\
	|W_3\rangle &=& \frac{1}{\sqrt3}(|100\rangle + |010\rangle + |001\rangle) \label{ghzwdef}
\end{eqnarray}
A three-qubit pure state in the computational basis takes the form
\begin{equation}
	|\psi_{ABC}\rangle = \sum_{i=1}^{8} \lambda_i |\psi_i\rangle \; \text{with}\; \sum_i |\lambda_i|^2 = 1,
	\label{eq:state}
\end{equation}
where $\{|\psi_i\rangle\}$ denotes the eight computational basis states $\{|000\rangle, |001\rangle, \ldots, |111\rangle\}$, the coefficients $\lambda_i \in \mathbb{C}$.

Any pure three-qubit state can be transformed into the following state by applying local unitary operations on it \cite{acinprl2000}.
\begin{eqnarray}
	|\psi_{ABC}\rangle &=& \lambda_1 |000\rangle + \lambda_2 {e}^{i\theta} |100\rangle + \lambda_3 |101\rangle \nonumber \\ &&+ \lambda_4 |110\rangle + \lambda_5 |111\rangle
\end{eqnarray}
where $\lambda_i \geq 0$, $\sum_i |\lambda_i|^2 =1$ and $\theta \in [0,\pi]$.
 The associated density operator $\rho_{ABC} = |\psi_{ABC}\rangle \langle\psi_{ABC}|$ has unit rank. \\
 
 \subsection*{Quantification of Multipartite Entanglement}
 Quantification of multipartite entanglement is challenging in both pure and mixed states \cite{plenio2007}. Given an entanglement measure for pure states, the corresponding measure for mixed states can be obtained by convex roof extension \cite{uhlmann1998}. The convex roof is obtained by minimizing the entanglement measure of a given mixed state over all possible decompositions of that state into pure states. As all elements in a decomposition are superpositions of the eigenstates of the given density matrix, the minimal value of the entanglement measure will depend on the possible corresponding values for those superpositions. Hence, despite the straightforward nature of its definition, the convex roof extension remains mathematically arduous to evaluate. At present, a general analytic method is available only for the concurrence of two-qubit mixed states \cite{aggarwal2021}. A genuine multipartite entanglement (GME) measure is an entanglement measure that satisfies the following: (i) It vanishes for all separable and biseparable states. (ii) It is non-zero for all genuine entangled states. \\
 Consider a three-qubit pure state described by the density matrix $\rho_{ABC}$. The GME concurrence of $\rho_{ABC}$ is defined as
 \begin{equation}
 	\CGME(\rho_{ABC})
 	= \min_i
 	\sqrt{2\bigl(1 - Tr[\rho_i^2]\bigr)}
 	\label{eq:cgme}
 \end{equation}
 where $\rho_i$ ($i = A, B, C$) denotes the single-qubit reduced density matrix
 obtained by tracing $\rho_{ABC} = {|\psi_{ABC}\rangle}{\langle\psi_{ABC}|}$ over the two complementary subsystems.

\subsubsection{Dataset Generation and Feature Engineering}
We generate a total of $250\,000$ states organised into six parts, each targeting a distinct region of the $\CGME$ spectrum and a specific entanglement class. The dataset composition is summarised in Table~\ref{tab:dataset}.
\begin{table}[h!]
	\caption{\label{tab:dataset}%
		Composition of the training dataset. The GME concurrence range is approximate and reflects the distribution achieved by each generation procedure.}
	\begin{ruledtabular}
		\begin{tabular}{lrc}
			Entanglement class  & Count  & $\CGME$ range \\
			\hline
			 $\alpha_k \neq 0$ for $k = 2$ to $8$ & 70\,000 & $[0,\,1]$       \\
			Fully separable       & 30\,000 & $\approx 0$     \\
			Biseparable           & 50\,000 & 
			$\approx 0$ \\
			Uniform concurrence   & 50\,000 & $(0,\,1]$       \\
			High concurrence      & 30\,000 & $[0.7,\,1]$     \\
			GHZ and W states	  & 20\,000 & $[0.894, \, 1]$ \\
			\hline
			Total                 & 250\,000 & $[0,\,1]$      \\
		\end{tabular}
	\end{ruledtabular}
	\label{3qubdata}
\end{table} 

\begin{enumerate}
\item[(i)] We generate $10\,000$ states for each $k \in \{2, 3, \ldots, 8\}$, such that $|\mathrm{supp}(\boldsymbol{\alpha})| = k$ where $\alpha = (\alpha_1, \alpha_2, ..., \alpha_8)^T$, i.e., exactly $k$ of the eight amplitudes $\{\alpha_i\}$ are non-zero. At each instance, $k$ positions are selected uniformly at random from the eight basis indices; real non-negative amplitudes are drawn uniformly and normalised so that $\sum|\alpha_i|^2 = 1$; and independent random phases $e^{i\varphi_j}$ with $\varphi_j$ sampled uniformly from $[0, 2\pi)$, are applied to each non-zero component. This procedure populates all \slocc{} classes and yields $70\,000$ states spanning a broad range of concurrence values.
\item[(ii)] A fully separable pure state takes the tensor product form
	$|\psi_{ABC}^{fs}\rangle = |\alpha_A\rangle \otimes |\beta_B\rangle \otimes |\gamma_C\rangle$, where each
	single-qubit state is drawn independently from the Haar measure on
	$\mathbb{C}^2$. By construction, $\CGME = 0$ for all such states, and
	they serve as unambiguous negative examples in training. We include
	$30\,000$ separable states.

\item[(iii)] A biseparable pure state is entangled across exactly one bipartition. It can be written as a product state in the bipartite system. The three classes of biseparable states are given as follows.
\begin{eqnarray}
	|\psi^{bs}_{A|BC}\rangle = |\alpha_A\rangle \otimes |\delta_{BC}\rangle\\
	|\psi^{bs}_{B|AC}\rangle = |\beta_B\rangle \otimes |\delta_{AC}\rangle\\
	|\psi^{bs}_{C|AB}\rangle = |\gamma_C\rangle \otimes |\delta_{AB}\rangle
\end{eqnarray}
where $|\delta\rangle$ denotes a bipartite entangled state.
We generate $50\,000$ biseparable
states distributed equally across the three bipartitions $A|BC$, $B|AC$, and
$C|AB$. For each bipartition, the entangled two-qubit subsystem is constructed as
\begin{eqnarray}
	|\varphi_{AB}\rangle = \cos\theta\,|00\rangle + \sin\theta\,|11\rangle,
	\; \theta \in (0,\,\pi/2),
	\label{eq:schmidt}
\end{eqnarray}
rotated by independent Haar-random local unitaries $U_1 \otimes U_2$ to cover
the full orbit of entangled two-qubit states. The separable qubit is drawn
independently from the Haar measure. The parameter $\theta$ is chosen so that
the entanglement entropy of the two-qubit subsystem exceeds $0.1$\,bits,
ensuring the biseparability. 
\item[(iv)] Furthermore, to prevent the training distribution from concentrating at low concurrence
values, we generate $50\,000$ states whose $\CGME$ values are approximately
uniform on $[0, 1]$. For each target value $C_{GME}$, drawn from a jittered
linspace on $[0, 1]$, we perform a binary search over the interpolation
parameter $t$ in the one-parameter family
\begin{eqnarray}
	|\psi(t)\rangle \propto \cos t\,|\psi_\mathrm{sep}\rangle
	+ \sin t\, |\psi_\mathrm{ent}\rangle,
	\; t \in [0,\,\pi/2],
	\label{eq:interp}
\end{eqnarray}
where $|\psi_\mathrm{sep}\rangle$ is a fresh Haar-random separable state and
$|\psi_\mathrm{ent}\rangle$ is a GHZ- or W-class GME state generated at each
iteration. Since $\CGME$ is monotone in $t$ along this path, the binary search
converges to within a tolerance of $\pm 0.015$ in at most 50 iterations.
\item[(v)] Preliminary experiments revealed systematic underestimation of $\CGME$ for
states with concurrence above approximately $0.7$. This arises from the comparatively sparse coverage of this regime in the initial dataset. The natural distribution of Haar random states concentrates at intermediate concurrence values, and previously genearted states do not adequately
compensate for this imbalance. We therefore supplement the dataset with
$30\,000$ states whose target concurrence values are drawn uniformly from
$[0.7, 1.0]$, using the same interpolation family as in \eqref{eq:interp},
initialised from the entangled end of the path and with a tighter convergence
tolerance of $\pm 0.005$ over 80 iterations.

\item[(vi)] To improve the coverage of the training set, we added $20\,000$ pure three-qubit states of the form \cite{shrutijtp25, uhlmann2008}
\begin{equation}
	|\psi(p)\rangle = \sqrt{p}\,|\mathrm{GHZ}\rangle + \sqrt{1-p}\,|W\rangle ,
\end{equation}
with $p$ drawn uniformly from $[0,1]$, which brings the total number of states to $250\,000$. Since $|\mathrm{GHZ}\rangle$ and $|W\rangle$ are orthogonal, these states are normalized for every $p$. For pure states the GME concurrence is computed exactly as the minimum of $\sqrt{2(1-\mathrm{Tr}\,\rho_i^{2})}$ over the three single-qubit reductions $\rho_i$, so all added targets are exact. It equals $\sqrt{8/9}\approx 0.943$ for the $W$ state ($p=0$) and $1$ for the GHZ state ($p=1$). In between it is not monotonic: it decreases to a minimum of $2/\sqrt{5}\approx 0.894$ at $p=0.4$ and then increases again. The added states therefore have $0.894 \lesssim C_{\mathrm{GME}} \le 1$, which populates the high-concurrence region of the dataset.
\end{enumerate}
The input feature vector corresponding to an arbitrary three-qubit state consists of third and fourth order moments of its partially transposed density matrix. The set $\mathcal{F}_1^{2 \otimes 2 \otimes 2}$ containing the six elements (or features) in the input vector is defined as follows:
\begin{eqnarray}
	\mathcal{F}_1^{2 \otimes 2 \otimes 2} = \{p_3^A, p_3^B, p_3^C, p_4^A, p_4^B, p_4^C\}
\end{eqnarray}
where
\begin{eqnarray}
	p_k^A &=& Tr[(\rho^{T_A})^k], \nonumber\\
	p_k^B &=& Tr[(\rho^{T_B})^k], \nonumber\\
	p_k^C &=& Tr[(\rho^{T_C})^k], \; \text{with}\; k = 3, 4
\end{eqnarray}
and $\rho^{T_X}$ represents the partial transposition of the three qubit pure state $\rho = |\psi_{ABC}\rangle \langle \psi_{ABC}|$ with respect to the subsystem $X \in \{A,B,C\}$ (Refer to Appendix I).\\
This is to note that the first and second order partial moments are redundant for our feature set. Since partial transposition preserves the Hilbert Schmidt norm, we have
\begin{eqnarray}
	p_1^X &=&	Tr[\rho^{T_X}] = Tr[\rho] = 1
\end{eqnarray}
and for pure states
\begin{eqnarray}
	p_2^X &=&	Tr[(\rho^{T_X})^2] = Tr[(\rho)^2] = 1 
\end{eqnarray}
where $X = A,B$, or $C$. The target value for each three-qubit state is determined by the GME concurrence defined in (\ref{eq:cgme}).  \\
To examine whether a richer set of inputs containing higher ordered moments improves the prediction, we also considered the following extended set of nine features. 
\begin{eqnarray}
		\mathcal{F}_2^{2 \otimes 2 \otimes 2} = \{p_3^A, p_3^B, p_3^C, p_4^A, p_4^B, p_4^C, p_5^A, p_5^B, p_5^C\}
\end{eqnarray}
We will further find that the additional features of 5th ordered PT moments however bring no significant improvement to our results. This indicates that the third and fourth ordered already contain almost all the information about the entanglement that the network can extract. 

\subsubsection{\label{sec:ann}Neural network architecture and training}

We employ a fully connected feedforward network with three hidden layers containing $64$, $32$ and $16$ units, respectively. The hyperbolic tangent ($\tanh$) is used as the activation function in all hidden layers, and the output layer is linear, as appropriate for regression onto the continuous target $\CGME\in[0,1]$. The architecture is summarized in Table~\ref{tab:arch}. For $n_f=6$ input features the network has $3073$ trainable parameters, which is small compared with the number of states in the dataset ($N=250\,000$) and limits the risk of overfitting.\\
\begin{table}[h]
	\caption{\label{tab:arch}%
		Neural network architecture. Here $n=|\mathcal{F}_1^{2\otimes2\otimes2}|=6$ is the number of input features.}
	\begin{ruledtabular}
		\begin{tabular}{lccc}
			Layer    & Units & Activation  & Parameters \\
			\hline
			Input    & $n_f=6$   & \textemdash & \textemdash \\
			Hidden 1 & 64    & $\tanh$     & $64(n+1)=448$ \\
			Hidden 2 & 32    & $\tanh$     & $32\times65=2080$ \\
			Hidden 3 & 16    & $\tanh$     & $16\times33=528$ \\
			Output   & 1     & linear      & $17$ \\
		\end{tabular}
	\end{ruledtabular}
\end{table}
The network is trained to minimize the mean squared error (MSE) between the predicted and true $\CGME$ values, using the scaled conjugate gradient (SCG) algorithm~\cite{moller1993}. Training runs for at most $200$ epochs with early stopping: it halts when the validation loss has not decreased for $20$ consecutive epochs, and the weights with the lowest validation loss are restored. No other regularization is applied. The hyperparameters are listed in Table~\ref{tab:hyper}.\\
The performance is evaluated by $10$-fold cross-validation with a separate validation fold. The data are randomly permuted once, and $N_{\mathrm{used}}=10\lfloor N/10\rfloor$ samples (any remainder is discarded) are divided into $K=10$ disjoint folds of equal size. In iteration $k=1,\dots,10$, fold $k$ is used as the test set, fold $(k \bmod 10)+1$ as the validation set, and the remaining eight folds as the training set, which gives an $80\%/10\%/10\%$ split. The validation set is used only for early stopping and the test set only for evaluation. The input features are standardized with the mean and standard deviation of the training set of each iteration, and the same transformation is applied to the validation and test sets.

\begin{table}[h]
	\caption{\label{tab:hyper}%
		Training hyperparameters.}
	\begin{ruledtabular}
		\begin{tabular}{ll}
			Hyperparameter           & Value \\
			\hline
			Optimizer                & Scaled conjugate gradient \\
			Loss function            & Mean squared error \\
			Maximum epochs           & 200 \\
			Early stopping patience  & 20 epochs \\
			Input normalization      & $z$-score (training set statistics) \\
			Train / val / test split & 80\% / 10\% / 10\% \\
		\end{tabular}
	\end{ruledtabular}
\end{table}
\subsubsection{\label{sec:results}Results and Discussion}
\begin{figure}[!htbp]
	\includegraphics[width=0.45\textwidth]{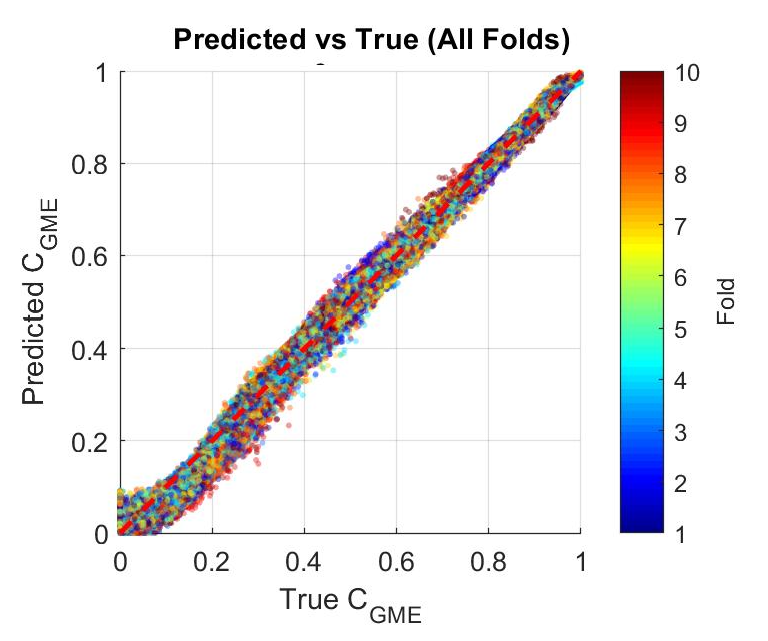}
	\caption{The plot represents the true GME concurrence  calculated using (\ref{eq:cgme}) on the $x$-axis and the predicted value using our ann architecture on the $y$-axis for the partial moments based feature set $\mathcal{F}_1^{2\otimes2\otimes2}$.}
	\label{regplot2}
\end{figure}

\noindent With the feature set $\mathcal{F}_1^{2\otimes2\otimes2}$ as input, the trained network reaches an aggregate coefficient of determination of $R^{2}=0.9969$ over the test folds of the $10$-fold cross-validation, in which every state appears in a test fold exactly once. Figure \ref{regplot2} compares the predicted and true values of $\CGME$ for all test folds combined. The points lie close to the ideal line $y=x$ over the whole range $0\le\CGME\le1$, and the linear fit has a slope and intercept close to $1$ and $0$, respectively, so there is no significant systematic bias. The scatter is largest at intermediate values of $\CGME$ and decreases towards $\CGME=1$. 
The mean over the ten folds is $R^{2}=0.9969\pm0.0006$, with fold values between $0.9961$ and $0.9978$, so the performance is stable with respect to the choice of the test fold. The corresponding errors are $\mathrm{RMSE}=0.0188\pm0.0019$ (mean $\pm$ standard deviation over folds), i.e., the typical error in $\CGME$ is about $0.01$ on a scale from $0$ to $1$. The validation scores ($R^{2}=0.9969\pm0.0006$) are consistent with the test scores, which indicates no significant overfitting. The full set of metrics is given in Table~\ref{tab:results}.\\
\begin{table}[h]
	\caption{\label{tab:results}%
		Cross validation summary on the test dataset for the feature set $\mathcal{F}_1^{2 \otimes 2 \otimes 2}$ }
		\renewcommand{\arraystretch}{1.3}
\begin{ruledtabular}
	\begin{tabular}{l c c c c}
		Metric  & Mean     & Std & Min & Max    \\
		\hline
		$R^2$  &  \textbf{ 0.996903}  &  0.000624 &  0.996065  &  0.997802 \\
		MSE & 0.000356  &  0.000071  &  0.000253 &   0.000452 \\
		RMSE    & 0.018780 &   0.001899  &  0.015906  &  0.021251 \\
	\end{tabular}
\end{ruledtabular}
\end{table}

\begin{figure}[!htbp]
	\centering
	\includegraphics[width=\columnwidth]{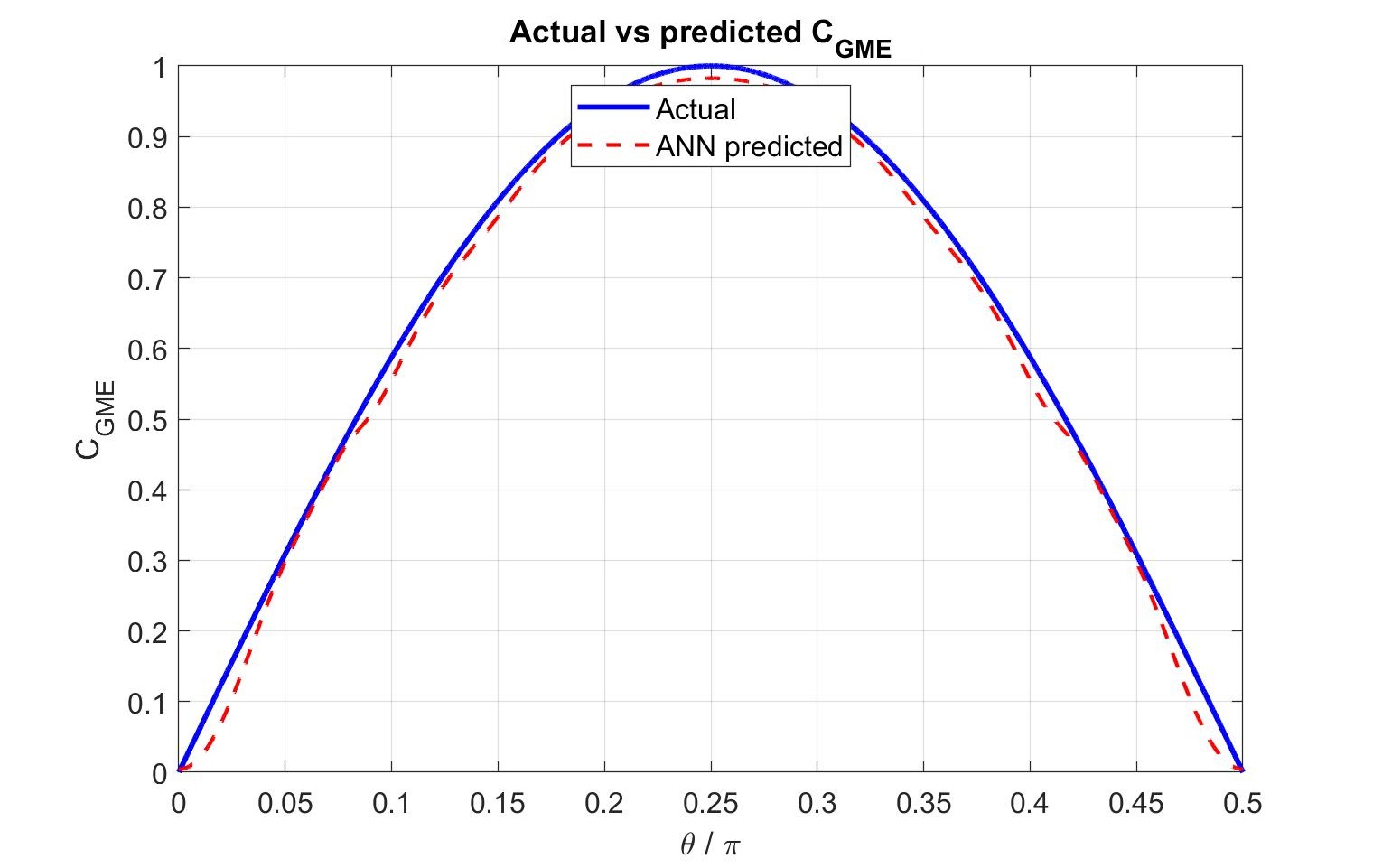}
	\caption{Predicted (dashed) and exact (solid) GME concurrence for the generalized GHZ states $|\psi(\theta)\rangle$ defined in (\ref{genghzdef}) as a function of $\theta/\pi$, for $N=10^{4}$ test states not used in training.}
	\label{fig:genghz}
\end{figure}

\noindent To test the generalization of the trained network beyond the states used in training, we evaluated it on a separate set of $N=10^{4}$ generalized GHZ states,
\begin{equation}
	|\psi(\theta)\rangle = \cos\theta\,|000\rangle + \sin\theta\,|111\rangle , \label{genghzdef}
\end{equation}
with $\theta$ uniformly spaced in $[0,\pi/2]$. None of these states were used during training or validation. For this family the GME concurrence is known exactly, $C_{\mathrm{GME}} = \sin 2\theta$, so the predictions can be compared directly with the true values over the full range, from the product states ($\theta = 0,\pi/2$) to the maximally entangled GHZ state ($\theta=\pi/4$). The network, which receives the same six input features as in training, reproduces this dependence with $R^{2} = 0.994195$ and $\mathrm{RMSE} = 0.023451$ (Fig.~\ref{fig:genghz}). \\
\noindent The predicted curve follows the position and height of the maximum at $\theta=\pi/4$ and the vanishing of $C_{\mathrm{GME}}$ at both ends. The predicted values are spread over a range similar to the true ones (standard deviations $0.314$ and $0.308$, respectively), so the network does not flatten the curve. The mean error is slightly negative ($-0.021$), indicating a small systematic underestimation of the concurrence. These results show that the network, trained on the dataset given in Table \ref{tab:dataset}, generalizes to a structured family of states that was not explicitly the part of the training data, and that the six partial moments based features contain enough information to quantify genuine multipartite entanglement for this class.

\subsubsection{Comparison}
Now we demonstrate a comparative analysis of our framework based on PT moments for quantification of three qubit states. In \cite{pan2024}, authors used the expectation values of Svetlichny operators as the input features in the artificial neural network. We compare the estimation of GME concurrence with the moment based features and the Svetlichny operators based features in the our proposed ANN model. The feature set $\mathcal{S}^{2 \otimes 2 \otimes 2}$ with expectation values of the eight Svetlichny operators is defined as follows:
\begin{eqnarray}
\mathcal{S}^{2 \otimes 2 \otimes 2} = \{ \langle X_1 X_2 X_3\rangle, \langle X_1 X_2 X_3',\rangle, \langle X_1 X_2' X_3\rangle,\nonumber\\ \langle X_1 X_2' X_3'\rangle,  \langle X_1' X_2 X_3\rangle, \langle X_1' X_2 X_3'\rangle, \nonumber \\ \langle X_1' X_2' X_3\rangle, \langle X_1' X_2' X_3'\rangle \}
\end{eqnarray}
where $X_1 = X_3 = \sigma_x$, $X_1'= X_3' = \sigma_z$, $X_2 = (\sigma_x + \sigma_z)/ \sqrt2$, $X_2' = (\sigma_x - \sigma_z)/ \sqrt2$.
The above expectation values are computed for the three-qubit states constructed in the original dataset as per the prescription given in Table-\ref{3qubdata}. For a fair comparison, the network was trained and evaluated with exactly the same architecture, hyperparameters, data and $10$-fold cross-validation procedure as before, and only the input features were changed. A comparison of the performance of the ANN model for the partial moments based features and the Svetlichny operator based features are given in Table-\ref{tab:comp3qub}.

\begin{table}[!htbp]
	\caption{\label{tab:comp3qub} Comparison of ANN model performance across the three feature sets for three-qubit states.}
	\renewcommand{\arraystretch}{1.3}
	\begin{ruledtabular}
		\begin{tabular}{lccc}
			Feature set & No.\ of features & $R^2$ & $\mathrm{RMSE}$ \\
			\hline
			$\mathcal{F}_1^{2 \otimes 2 \otimes 2}$ & 6 & 0.9969 & 0.018780 \\
			$\mathcal{F}_2^{2 \otimes 2 \otimes 2}$ & 9 & 0.9972 & 0.018558 \\
	 $\mathcal{S}^{2 \otimes 2 \otimes 2}$ & 8 & 0.4095 & 0.260545 \\
		\end{tabular}
	\end{ruledtabular}
\end{table}
\noindent With the Svetlichny operator based features in the set  $\mathcal{S}^{2 \otimes 2 \otimes 2}$ , the network reaches only $R^{2}=0.4417$ compared with $R^{2}=0.9969$ for PT moment based features. This shows that the performance of the network is determined mainly by the information contained in the inputs and not by the network itself. There is a comparable performance of the model using feature sets $\mathcal{F}_1^{2 \otimes 2 \otimes 2}$ and 	$\mathcal{F}_2^{2 \otimes 2 \otimes 2}$. It shows that the third and fourth order PT moments are sufficient to estimate the amount of entanglement in three-qubit states.
\section{Conclusion}
Quantifying entanglement in unknown quantum states is a fundamental challenge in quantum information theory. We present a neural network based framework to address this problem. We achieve a reliable entanglement prediction using concurrence and GME concurrence measure in two-qubit and three-qubit systems, respectively. Our approach uses estimation of PT moments from randomized measurement settings to generate training labels. The model demonstrates consistent improvement in prediction accuracy in two-qubit as well as three-qubit systems. \\
While the moment based criteria provides a practical test for detecting entanglement, it is inconclusive for a broad class of entangled states. In this work, we show that PT moments can go beyond detection and provide a quantitative estimate of entanglement where the well known detection criteria fails.
These results demonstrate that a compact set of randomized measurements statistics can carry sufficient information to estimate the amount of entanglement with reasonable accuracy, without access to the full density matrix. A natural direction for future work is the development of adaptive measurement
strategies, potentially enabling higher accuracy with fewer settings. Extension to higher dimensional mixed states and to systems beyond three qubits is also of practical interest.

\section{Acknowledgements} 
S.A. acknowledges financial support by Council of Scientific and Industrial Research, Government of India (Grant No. 08/0133(23695)/2025-EMR-I).

\section{Declaration of Competing Interests}  
The authors declare that they have no known competing financial interests or personal relationships
that could have appeared to influence the work reported in this paper.

\section{Code availability} The code that supports the findings of this study is available upon reasonable request.

\section{Appendix I: Partial Transposition on Three-Qubit States}
In this section we present the density matrix representation of three qubit states after partial transposition is applied on them.
Let $\rho_{AB}$ be a density matrix representing a two-qubit state.
\begin{eqnarray}
	\rho_{AB} = \begin{pmatrix}
		B_{11} & B_{12}\\
		B_{12}^\dagger & B_{22}
	\end{pmatrix}
\end{eqnarray}
where 
\begin{eqnarray}
	B_{11} = \begin{pmatrix}
		\rho_{11} & \rho_{12} \\
		\rho_{12}^* & \rho_{22}
	\end{pmatrix};\;
	B_{12} = \begin{pmatrix}
		\rho_{13} & \rho_{14} \\
		\rho_{23} & \rho_{24}
	\end{pmatrix};\;
	B_{22} = \begin{pmatrix}
		\rho_{33} & \rho_{34} \\
		\rho_{34}^* & \rho_{44}
	\end{pmatrix} \nonumber
\end{eqnarray}
The partially transposed matrices of $\rho_{AB}$ with respect to the subsystems $A$ and $B$ are given as follows:
\begin{eqnarray}
	\rho_{AB}^{T_A} =  \begin{pmatrix}
		B_{11} & B_{12}^\dagger\\
		B_{12} & B_{22}
	\end{pmatrix} \;\text{and}\;
	\rho_{AB}^{T_B} =
	\begin{pmatrix}
		B_{11}^\mathcal{T} & B_{12}^\mathcal{T}\\
		(B_{12}^\dagger)^\mathcal{T} & B_{22}^\mathcal{T}
	\end{pmatrix}
\end{eqnarray}
where $\mathcal{T}$ represents the matrix transpose.
Consider a three-qubit state represented by the density matrix $\rho_{ABC}$ as follows:
\begin{eqnarray}
	\rho_{ABC} = \begin{pmatrix}
		\rho_{11}   & \rho_{12}   & \rho_{13}   & \rho_{14}   & \rho_{15}   & \rho_{16}   & \rho_{17}   & \rho_{18} \\
		\rho_{12}^* & \rho_{22}   & \rho_{23}   & \rho_{24}   & \rho_{25}   & \rho_{26}   & \rho_{27}   & \rho_{28} \\
		\rho_{13}^* & \rho_{23}^* & \rho_{33}   & \rho_{34}   & \rho_{35}   & \rho_{36}   & \rho_{37}   & \rho_{38} \\
		\rho_{14}^* & \rho_{24}^* & \rho_{34}^* & \rho_{44}   & \rho_{45}   & \rho_{46}   & \rho_{47}   & \rho_{48} \\
		\rho_{15}^* & \rho_{25}^* & \rho_{35}^* & \rho_{45}^* & \rho_{55}   & \rho_{56}   & \rho_{57}   & \rho_{58} \\
		\rho_{16}^* & \rho_{26}^* & \rho_{36}^* & \rho_{46}^* & \rho_{56}^* & \rho_{66}   & \rho_{67}   & \rho_{68} \\
		\rho_{17}^* & \rho_{27}^* & \rho_{37}^* & \rho_{47}^* & \rho_{57}^* & \rho_{67}^* & \rho_{77}   & \rho_{78} \\
		\rho_{18}^* & \rho_{28}^* & \rho_{38}^* & \rho_{48}^* & \rho_{58}^* & \rho_{68}^* & \rho_{78}^* & \rho_{88}
	\end{pmatrix}.
\end{eqnarray}
The state $\rho_{ABC}$ can be represented in the block matrix form as follows:
\begin{equation}\label{eq:rho_block}
	\rho_{ABC} =
	\begin{pmatrix}
		M_{11}         & M_{12}         & M_{13}         & M_{14} \\
		M_{12}^\dagger & M_{22}         & M_{23}         & M_{24} \\
		M_{13}^\dagger & M_{23}^\dagger & M_{33}         & M_{34} \\
		M_{14}^\dagger & M_{24}^\dagger & M_{34}^\dagger & M_{44}
	\end{pmatrix},
\end{equation}
where each $M_{ij}$ is a $ 2 \times 2$ block matrix given as
\begin{equation}
	M_{11} =
	\begin{pmatrix}
		\rho_{11}   & \rho_{12} \\
		\rho_{12}^* & \rho_{22}
	\end{pmatrix},
	\qquad
	M_{12} =
	\begin{pmatrix}
		\rho_{13} & \rho_{14} \\
		\rho_{23} & \rho_{24}
	\end{pmatrix}.
\end{equation}
and so on.
The matrix obtained after partial transposition on the subsystems $A, B$ and $C$, respectively, can be expressed as follows:
\begin{eqnarray}
	\rho_{ABC}^{T_A} = [\mathcal{T} \otimes \mathbb{I} \otimes \mathbb{I}] (\rho_{ABC}) = \begin{pmatrix}
		M_{11}         & M_{12}        & M_{13}^\dagger         & M_{14}^\dagger \\
		M_{12}^\dagger & M_{22}         & M_{23}^\dagger        & M_{24}^\dagger \\
		M_{13} & M_{23} & M_{33}         & M_{34} \\
		M_{14} & M_{24} & M_{34}^\dagger & M_{44}
	\end{pmatrix}
\end{eqnarray},

\begin{eqnarray}
	\rho_{ABC}^{T_B} = [\mathbb{I} \otimes \mathbb{T} \otimes \mathbb{I}] (\rho_{ABC}) = \begin{pmatrix}
		M_{11}         & M_{12}^\dagger         & M_{13}         & M_{23} \\
		M_{12} & M_{22}         & M_{14}         & M_{24} \\
		M_{13}^\dagger & M_{14}^\dagger & M_{33}         & M_{34}^\dagger \\
		M_{23}^\dagger & M_{24}^\dagger & M_{34} & M_{44}
	\end{pmatrix}
\end{eqnarray},

\begin{eqnarray}
	\rho_{ABC}^{T_C} = [\mathbb{I} \otimes \mathbb{I} \otimes \mathcal{T}] (\rho_{ABC}) = \begin{pmatrix}
		M_{11}         & M_{12}^\dagger         & M_{13}^\dagger         & M_{14}^\dagger \\
		M_{12} & M_{22}         & M_{23}^\dagger         & M_{24}^\dagger \\
		M_{13} & M_{23} & M_{33}         & M_{34}^\dagger \\
		M_{14} & M_{24} & M_{34} & M_{44}
	\end{pmatrix}
\end{eqnarray}.

\end{document}